\PassOptionsToPackage{unicode=true}{hyperref}
\documentclass[raggedbottom]{aastex701}
\usepackage{amsmath,amssymb,booktabs,placeins}
\shorttitle{The Active Asteroid 311P/PANSTARRS}
\shortauthors{Bolin et al.}
\journalinfo{The Astrophysical Journal Letters}
\begin{document}
\hypersetup{pdftitle={The Discovery and Characterization of the Active Asteroid 311P/PANSTARRS (P/2013 P5)},pdfauthor={Bryce T. Bolin, Larry Denneau, Roberto Bonamico, Dimitrios Athanasopoulos, Marco Micheli, David J. Tholen, Josef Hanu\v{s}, Richard J. Wainscoat, Marco Delbo, Christoffer Fremling, Cicero X. Lu, Laura-May Abron, E. Rodrigo Carrasco, Kristin Chiboucas, Aleksandar Cikota, Jeong-Eun Heo, Brian C. Lemaux, Callie Matulonis, Teo Mo\v{c}nik, John T. Rayner, Henrique Reggiani, Mat\'ias Rodr\'iguez-Henr\'iquez, Roque Ruiz-Carmona, Sunny Stewart, Josh Walawender}}
\title{The Discovery and Characterization of the Active Asteroid 311P/PANSTARRS (P/2013 P5)}
\correspondingauthor{Bryce T. Bolin}
\author[orcid=0000-0002-4950-6323]{Bryce T. Bolin}
\affiliation{Eureka Scientific, Inc., 2452 Delmer Street, Suite 100, Oakland, CA 94602-3017, USA}
\email[show]{bolin.astro@gmail.com}
\author[orcid=0000-0002-7034-148X]{Larry Denneau}
\affiliation{Institute for Astronomy, University of Hawai\kern.04em\textquoteleft i, Honolulu, HI 96822, USA}
\email{}
\author[orcid=0009-0001-6475-144X]{Roberto Bonamico}
\affiliation{BSA Osservatorio (K76), 12038 Savigliano, Cuneo, Italy}
\email{}
\author[orcid=0000-0002-2655-6459]{Dimitrios Athanasopoulos}
\affiliation{IAASARS, National Observatory of Athens, Metaxa \& Vas. Pavlou St., 15236, Penteli, Athens, Greece}
\email{}
\author[orcid=0000-0001-7895-8209]{Marco Micheli}
\affiliation{ESA NEO Coordination Centre, Planetary Defence Office, Largo Galileo Galilei, 1, 00044 Frascati (RM), Italy}
\email{}
\author[orcid=0000-0003-0773-1888]{David J. Tholen}
\affiliation{Institute for Astronomy, University of Hawai\kern.04em\textquoteleft i, Honolulu, HI 96822, USA}
\email{}
\author[orcid=0000-0002-2934-3723]{Josef Hanu\v{s}}
\affiliation{Charles University, Faculty of Mathematics and Physics, Institute of Astronomy, 180 00 Prague, Czech Republic}
\email{}
\author[orcid=0000-0002-1341-0952]{Richard J. Wainscoat}
\affiliation{Institute for Astronomy, University of Hawai\kern.04em\textquoteleft i, Honolulu, HI 96822, USA}
\email{}
\author[orcid=0000-0002-8963-2404]{Marco Delbo}
\affiliation{Universit\'e C\^ote d'Azur, Observatoire de la C\^ote d'Azur, CNRS, Laboratoire Lagrange, Nice, France}
\email{}
\author[orcid=0000-0002-4223-103X]{Christoffer Fremling}
\affiliation{Caltech Optical Observatories, California Institute of Technology, Pasadena, CA 91125, USA}
\email{}
\author[orcid=0000-0001-9352-0248]{Cicero X. Lu}
\affiliation{International Gemini Observatory, NSF NOIRLab, Hilo, HI 96720, USA}
\email{}
\author[orcid=0009-0000-8709-5273]{Laura-May Abron}
\affiliation{Los Angeles Astronomical Society, 2800 East Observatory Road, Los Angeles, CA 90027, USA}
\email{}
\author[orcid=0000-0002-7272-9234]{E. Rodrigo Carrasco}
\affiliation{International Gemini Observatory, NSF NOIRLab, La Serena, Chile}
\email{}
\author[orcid=0000-0002-9020-5004]{Kristin Chiboucas}
\affiliation{International Gemini Observatory, NSF NOIRLab, Hilo, HI 96720, USA}
\email{}
\author[orcid=0000-0001-7101-9831]{Aleksandar Cikota}
\affiliation{International Gemini Observatory, NSF NOIRLab, La Serena, Chile}
\email{}
\author[orcid=0000-0003-2530-3000]{Jeong-Eun Heo}
\affiliation{International Gemini Observatory, NSF NOIRLab, La Serena, Chile}
\email{}
\author[orcid=0000-0002-1428-7036]{Brian C. Lemaux}
\affiliation{International Gemini Observatory, NSF NOIRLab, Hilo, HI 96720, USA}
\email{}
\author{Callie Matulonis}
\affiliation{NASA Infrared Telescope Facility, Institute for Astronomy, University of Hawai\kern.04em\textquoteleft i, Hilo, HI 96720, USA}
\email{}
\author[orcid=0000-0003-4603-556X]{Teo Mo\v{c}nik}
\affiliation{International Gemini Observatory, NSF NOIRLab, Hilo, HI 96720, USA}
\email{}
\author[orcid=0000-0002-3165-159X]{John T. Rayner}
\affiliation{Institute for Astronomy, University of Hawai\kern.04em\textquoteleft i, Honolulu, HI 96822, USA}
\email{}
\author[orcid=0000-0001-6533-6179]{Henrique Reggiani}
\affiliation{International Gemini Observatory, NSF NOIRLab, La Serena, Chile}
\email{}
\author[orcid=0009-0001-9216-826X]{Mat\'ias Rodr\'iguez-Henr\'iquez}
\affiliation{International Gemini Observatory, NSF NOIRLab, Hilo, HI 96720, USA}
\email{}
\author[orcid=0000-0001-7518-1393]{Roque Ruiz-Carmona}
\affiliation{International Gemini Observatory, NSF NOIRLab, La Serena, Chile}
\email{}
\author{Sunny Stewart}
\affiliation{International Gemini Observatory, NSF NOIRLab, Hilo, HI 96720, USA}
\email{}
\author[orcid=0000-0002-6092-8295]{Josh Walawender}
\affiliation{W. M. Keck Observatory, Kamuela, HI 96743, USA}
\email{}
\begin{abstract}
We present the discovery of the active asteroid 311P/PANSTARRS by Pan-STARRS1 on 2013 August 15 and its characterization with IRTF, APO, Gemini North and South, and Keck in 2023--2025. All four discovery images show a tail at position angle $236^\circ$. The next night we traced it $\sim70''$ southwest ($60{,}000~{\rm km}$ projected) at $239^\circ$ with the UH $2.24~{\rm m}$ telescope. No tail appears in 40 Gemini South images from 2025 August 13--14. For $100\,\mu$m grains (density $1000~{\rm kg~m^{-3}}$, albedo 0.05) accelerated by radiation pressure, $3\sigma$ limits on steady emission are $0.11~{\rm kg\,s^{-1}}$ from annular photometry and $0.017~{\rm kg\,s^{-1}}$ for a narrow antisolar tail. Convex inversion (348 measurements, 28 light curves) favors a 2.56~hr sidereal period for all four limits ($3^\circ$--$10^\circ$) on the angle between the spin and maximum-inertia axes. At the nominal $5^\circ$ limit, 2.706~hr is the next distinct minimum. At 2.56~hr the median ecliptic poles $(\lambda,\beta)$ are $(341.1^{+6.6}_{-5.6},-40.8^{+5.2}_{-8.0})$ and $(157.2^{+8.4}_{-6.3},-54.5^{+6.8}_{-7.2})$ in degrees. Pooling retrograde solutions gives $a/b=1.12\pm0.03$ and $c/b=0.56^{+0.09}_{-0.10}$ (16th--84th bootstrap percentiles). At this period, rotational mass shedding may have contributed to the dust loss observed in 2013.

Our 0.460--1.010~$\mu$m Gemini North spectrum has a slope of $+0.91\pm0.50\%$ per $0.1\,\mu$m over 0.465--0.835~$\mu$m. Synthetic Sloan colors are $g-r=0.550\pm0.036$, $r-i=0.123\pm0.013$, and $i-z=0.006\pm0.016$~mag. Keck/MOSFIRE gives $Y-J=0.07\pm0.17$~mag (AB). The Bus--DeMeo Cg template best fits the continuum and $Y-J$ ($\chi^2_\nu=0.520$, $\nu=28$). We favor the C complex and find no significant $1\,\mu$m band. A C-type albedo of 0.05 implies a spherical equivalent diameter of $883~{\rm m}$. At the planned 2034 rendezvous, \textit{Tianwen-2} will test the spin period and search for renewed activity.
\end{abstract}

\NewPageAfterKeywords
\section{Introduction}
Active asteroids are small bodies on asteroidal orbits that develop comet-like comae or tails. Impacts, rotational mass shedding, and the sublimation of ice can all release dust from their surfaces \citep{jewitt15IV}. We refer to active asteroids in the main belt as main-belt comets when there is evidence for sublimation \citep{Jewitt2022MBCscometsIII}.

When we discovered 311P/PANSTARRS (P/2013 P5, hereafter 311P) with Pan-STARRS1 (PS1) on 2013 August 15, we could distinguish only one thin tail \citep[CBET~3639]{obsBolin2013}. Less than a month later, \citet{jewitt13} resolved six. Some of the dust visible in September had left the nucleus months before discovery \citep{obsHainaut2014,moreno14}. Following the tails through 2014 February, \citet{jewitt15} identified nine ejections between 2013 March and December.

Dust from a single ejection can remain visible for months. Recurrent emission near perihelion is stronger evidence for sublimation. For 313P/Gibbs, \citet{hsieh15Gibbs} inferred at least three months of emission in both 2003 and 2014. The two components of P/2016~J1 (PANSTARRS) likely separated near one perihelion and both became active $\sim250$~days before the next \citep{moreno17J1}. In 238P/Read, \citet{kelley23Read} detected water vapor directly.

The presence of ice in dust grains does not establish that sublimation released them. \citet{xie25ice} detected water ice in the debris disk of HD~181327. Around $\beta$~Pictoris, \citet{betti26ice} inferred that frequent collisions replenish grains containing amorphous water ice and CO$_2$ ice.

The Vera C. Rubin Observatory can track the duration of asteroid activity \citep{rubin20LSST}. For P/2026 N2, the first comet discovered there \citep{McLeod2026N2MPEC}, we measured a change in reduced $i$ magnitude of only $0.07\pm0.07$~mag within $\sim1000$~km of the nucleus in Rubin and Keck images spanning 102~days around perihelion. Unless large, slow grains dominated the scattering cross section, continued emission had to replace the dust swept out by radiation pressure \citep{bolin26N2}.

Fitting synchrones and syndynes to the edges of eight tails of 311P (A--H), \citet{liu23} set upper limits of 2--8~days on individual ejection durations for negligible ejection speeds. The brightness profiles out to $18''$ implied a dust loss of at least $3\times10^7$~kg between 2013 March and October for a grain density of 3.3~g~cm$^{-3}$ and geometric albedo of 0.29. They suggested that rotational instability or an initial impact could have triggered a series of avalanches.

From Zwicky Transient Facility photometry, \citet{ye19Gault} dated two outbursts of (6478)~Gault to 2018 October and December. Gault's three tails trace episodes lasting $\sim10$--20~days between 2018 October and 2019 February \citep{jewitt19Gault}. At its $\sim2.5$~hr rotation period in quiescence \citep{purdum21Gault}, Gault would have completed $\sim100$--200 rotations during each episode. Near the critical spin rate, regolith can slide toward the equator, where the effective gravity is lowest \citep{scheeres15Slides}.

After the dust faded, \citet{jewitt18} recorded a single V-shaped minimum $\sim0.3$~mag deep in 5.4~hr of Hubble Space Telescope (HST) photometry on 2015 March 19. If the minimum was a mutual event in a binary, its recurrence would constrain the orbital period, leaving the spin of either component undetermined.

After returning samples from the near-Earth asteroid (469219) Kamo\textquoteleft{}oalewa, \textit{Tianwen-2} is expected to rendezvous with 311P in late 2034 \citep{liMission24,zhang25,zhangNat25}. In their mission overview, \citet{zhang26} describe 311P as a likely S-type asteroid with a rotation period longer than 5.4~hr.

We measured the extent, direction and brightness of the tail on the first two nights. At later apparitions we searched for a shallower periodic modulation and renewed activity and measured the visible spectrum and near-infrared color.

\setlength{\skip\footins}{13pt plus 1pt minus 1pt}
\section{Discovery and Observations}
\begin{deluxetable*}{llllrrr}
\tabletypesize{\small}
\tablecaption{Discovery, recovery, and 2023--2025 observations of 311P\label{tab:log}}
\tablehead{\colhead{UT date} & \colhead{Facility/instrument} & \colhead{Band or mode} & \colhead{Exposures} & \colhead{$r_h$} & \colhead{$\Delta$} & \colhead{$\alpha$}\\
 & & & & \colhead{(au)} & \colhead{(au)} & \colhead{(deg)}}
\startdata
2013 Aug 15 & PS1/GPC1       & $w$           & 4           & 2.147 & 1.192 & 12.0\\
2013 Aug 16 & UH88/Tek CCD   & $r'$          & 3           & 2.146 & 1.186 & 11.6\\
2023 Oct 14 & IRTF/MORIS     & LPR 600       & 20 used & 1.963 & 1.019 & 13.1\\
2024 Jan 01 & APO/ARCTIC     & $r$           & 72 used & 1.935 & 1.289 & 27.1\\
2024 Jan 03 & Gemini/GMOS-N  & R150 spectrum & 3           & 1.935 & 1.310 & 27.6\\
2024 Feb 19 & Keck/MOSFIRE   & $Y,J$   & 5 per band  & 1.946 & 1.817 & 30.2\\
2025 Aug 13--14 & Gemini/GMOS-S & $i$        & 40          & 2.441 & 2.439 & 24.0
\enddata
\tablecomments{Heliocentric distance $r_h$, observer distance $\Delta$ and phase angle $\alpha$ are representative of each visit. The inversion uses the long MORIS exposures, the selected ARCTIC images, all individual GMOS-S images and the archival photometry in Appendix~\ref{app:programs311}.}
\end{deluxetable*}

\subsection{Pan-STARRS1 discovery and initial follow-up}\label{sec:discovery}

The 1.8~m PS1 telescope on Haleakal\=a recorded 311P in four 45~s $w$-band exposures between 11:56 and 13:03~UT on 2013 August 15 (Table~\ref{tab:log}, Figure~\ref{fig:obs_discovery}(a)). The discovery magnitudes ranged from 20.9 to 21.1~mag. B.~T.~Bolin, L.~Denneau, M.~Micheli, and R.~J.~Wainscoat reported a nearly stellar head and a thin tail extending $\sim30''$ ($\sim26{,}000$~km in projection) at a position angle (PA) of $\sim255^\circ$ east of north \citep{obsBolin2013}. 311P moved $33''$ in 67~minutes, or $0.37''$ of motion per exposure.

On August 16, M.~Micheli recovered 311P with the University of Hawai\kern.04em\textquoteleft i 2.24~m telescope (UH88) on Maunakea. Starting at 10:53:03~UT, 22.4~hr after the midpoint of the PS1 sequence, we obtained three 120~s $r'$ exposures while tracking 311P. Binning the $2048\times2048$ Tektronix CCD $2\times2$ gave $0.44''$~pixel$^{-1}$ over a $7.5'\times7.5'$ field. Field stars moved $2.44''$ relative to 311P between the first and last exposure midpoints.

Micheli and D.~J.~Tholen reported a tail at least $90''$ long at PA $238^\circ$ \citep{obsBolin2013}. Several field stars lay near the tail. For display, we subtracted their fitted profiles before averaging the images in the frame of 311P (Figure~\ref{fig:obs_discovery}(c)). We measured the tail in the original exposures, masking field sources independently of the subtraction (Appendix~\ref{sec:obs_methods}).

The Minor Planet Center posted 311P on its Near-Earth Object Confirmation Page. T.~Lister reported a coma $\sim4''$ across and a $\sim17''$ tail at the same PA in a stack of twelve 200~s exposures obtained on August 27.0~UT with a Las Cumbres Observatory (LCO) 1~m telescope at Sutherland, South Africa \citep[CBET~3639]{obsBolin2013}. Differences in surface brightness sensitivity affect the apparent tail length.

Additional astrometry came from LCO at Cerro Tololo, Chile, and the Astronomical Research Observatory in Westfield, Illinois. On August 27, CBET~3639 and MPEC~2013-Q37 reported the preliminary inner-belt orbit computed by G.~V.~Williams ($a=2.191$~au, $e=0.117$, $i=4.98^\circ$) \citep{obsBolin2013,mpec13}.

O.~R.~Hainaut, K.~J.~Meech, and colleagues began monitoring 311P at the Canada--France--Hawaii Telescope on August 30 and followed it with several telescopes through October 5 \citep{obsHainaut2014}. From streamers in early September images taken with the New Technology Telescope (NTT), they dated two peaks in dust emission to June 14 and July 22, with uncertainties of 10 and 3~days, respectively. \citet{jewitt13} inferred from the orientations of the six tails on September 10 and 23 that two ejections occurred after discovery.

F.~Moreno, J.~Licandro, and colleagues resolved an additional tail, G, with OSIRIS at the Gran Telescopio Canarias on October 7 \citep{moreno14}. On November 8, only a narrow northeast tail remained visible, partly because the line of sight lay closer to the orbital plane.

\subsection{Observations at subsequent apparitions}

Our archival photometry includes 59 measurements on four nights with NTT/EFOSC2 and 87 from 14 HST/WFC3 visits (Appendix~\ref{app:programs311}). Five additional light curves came from VLT/FORS2 under ESO program 097.C-0912(A) (PI J.~Agarwal). The 70 measurements comprise 8 on 2016 June 8, 3 on July 6, 21 on August 3, and 11 and 27 on September 6 and 26, respectively. \citet[Table~A.2]{martino25} list the June 8 visit but none of the other four.

On 2023 October 14 UT, B.~T.~Bolin\footnote{\label{fn:irtf}Astronomer observing with the Infrared Telescope Facility, which is operated by the University of Hawaii under contract 80HQTR24DA010 with the National Aeronautics and Space Administration.} and C.~X.~Lu\textsuperscript{\ref{fn:irtf}} observed 311P at the NASA Infrared Telescope Facility (IRTF) with the MIT Optical Rapid Imaging System \citep[MORIS,][]{obsGulbis2011}. The 20 long exposures span 1.78~hr. On 2024 January 1 we used ARCTIC on the Apache Point Observatory (APO) 3.5~m telescope, as in our light-curve study of the interstellar object 1I/\textquoteleft Oumuamua \citep{bolin1i}. B.~T.~Bolin measured the 72~$r$ exposures of 311P used for both the infrared normalization and the inversion (Appendices~\ref{app:reflect} and~\ref{app:spin}).

We obtained three spectra with the Gemini Multi-Object Spectrograph at Gemini North on 2024 January 3 \citep[GMOS-N,][]{obsHook2004} and imaged 311P in $Y$ and $J$ with Keck~I/MOSFIRE on February 19 \citep{obsMcLean2010,obsMcLean2012}. On 2025 August 13--14 we obtained 40 $i$ images with GMOS at Gemini South \citep[GMOS-S,][]{obsGimeno2016}.

\vspace{-2pt}
\section{Results}
\subsection{Dust on 2013 August 15 and 16}\label{sec:obs_imaging}

\begin{figure*}[p]
\centering
\includegraphics[width=.892\textwidth]{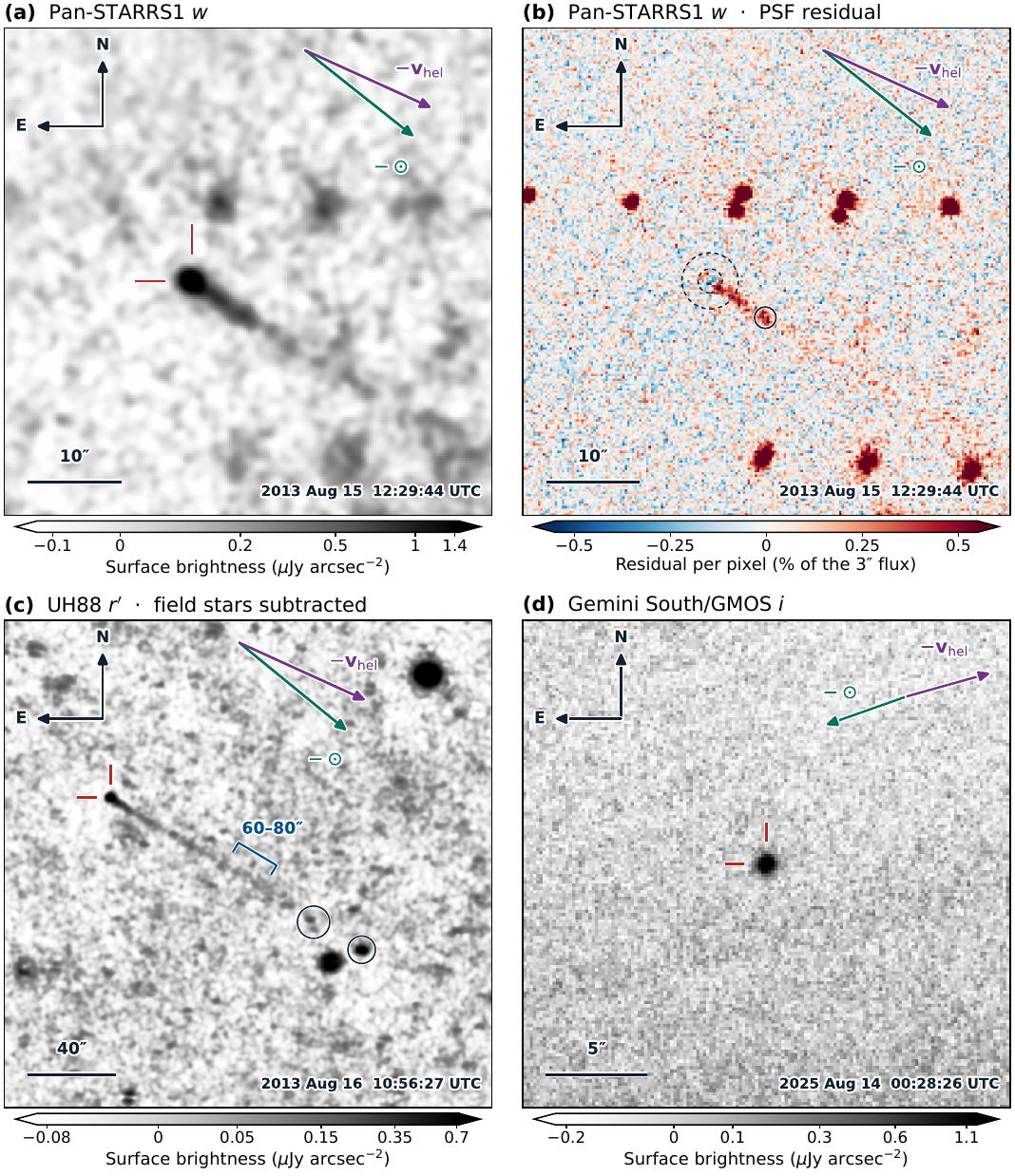}
\caption{311P at discovery and recovery in 2013 August and during the 2025 August follow-up. North is up and east is left. Red ticks mark the photocenter. Times give the mean exposure midpoint in UTC for each stack. Green and purple arrows show the projected antisolar and negative heliocentric velocity directions.
(a) Median of four 45~s PS1 $w$ images registered on 311P. Field stars appear at multiple positions.
(b) Mean PS1 residual after subtraction of the trailed stellar profile normalized within $1''$. Each pixel gives a percentage of the flux within $3''$. Dashed circles mark $1.3''$ and $3''$. The solid circle marks a field source $7.07''$ from 311P in the fourth exposure. Each PS1 field spans $52''$.
(c) Mean of three 120~s UH88 $r'$ images after field-star subtraction. The field spans $220''$ and the $40''$ bar corresponds to 34,400~km. The blue bracket marks the outermost $20''$ interval meeting our detection criterion at PA $239.2^\circ$. Circles mark cataloged field sources near the tail axis.
(d) Median of 40 Gemini South $i$ images (6000~s) registered on 311P. The field spans $24''$ and the $5''$ bar corresponds to 8845~km. We smoothed (a) and (c) for display with Gaussian kernels of $\sigma=0.50''$ and $0.86''$, respectively.\label{fig:obs_discovery}\label{fig:gmos_stack}}
\end{figure*}

A single tail extends southwest in all four PS1 images (Figure~\ref{fig:obs_discovery}(a) and (b)). The same feature appears in the PS1 stack of \citet[Figure~7(c)]{hsieh15} and the UH88 images the next night. In September, \citet{martino25} measured a broadened profile. Between $3''$ and $6''$ from the photocenter, the brightest of the 18 sectors spans PA $220^\circ$--$240^\circ$ in each of the seven PS1 and UH88 exposures \citep{sonnett11,ferellec23}.

\begin{figure*}[!t]
\centering
\includegraphics[width=.985\textwidth]{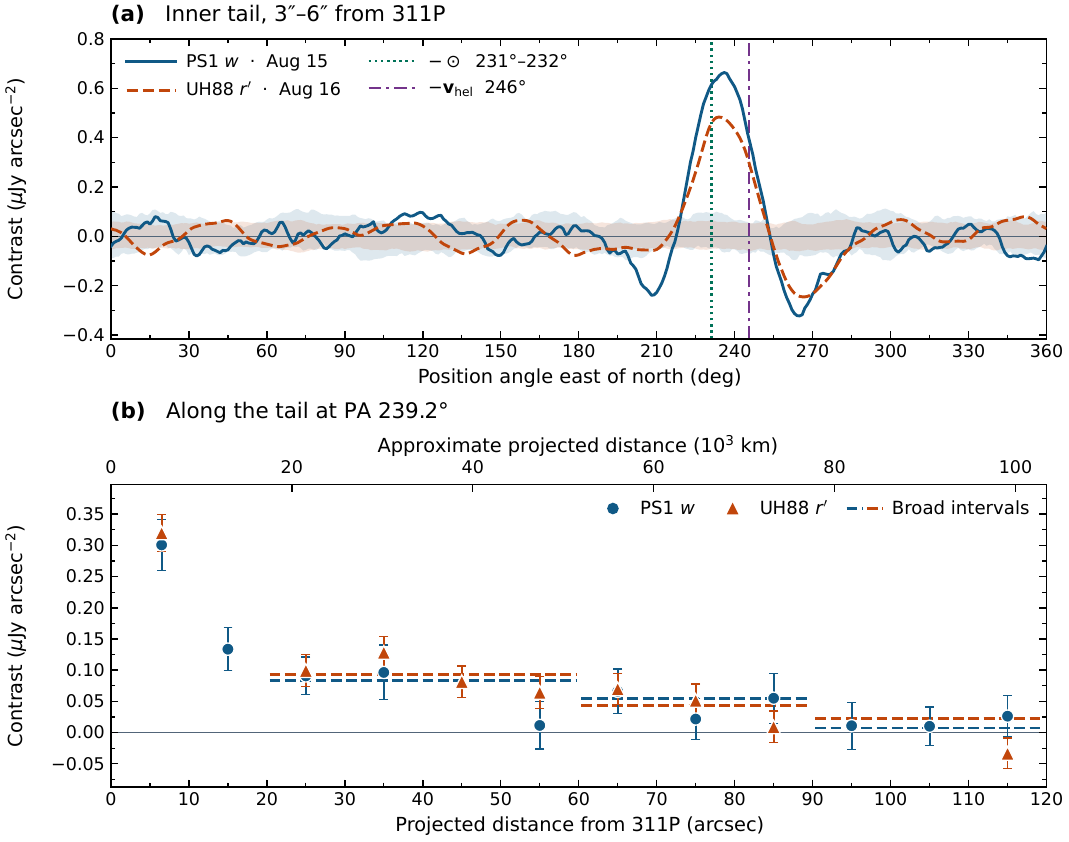}
\caption{Surface brightness contrast between a strip through the tail of 311P and the mean of two flanking strips. Blue and orange denote the PS1 $w$ and UH88 $r'$ observations, respectively.
(a) Contrast in the median images as a function of PA, measured $3''$--$6''$ from 311P. A flanking strip crossing the tail gives a negative contrast. Shading spans the central 68\% of the contrasts measured around artificial point sources. The dotted and dot-dashed lines mark the approximate antisolar and negative heliocentric velocity directions.
(b) Contrast along PA $239.2^\circ$, determined from the UH88 images at $20''$--$60''$. Circles and triangles give the means in the $3''$--$10''$ interval and successive $10''$ intervals. We leave gaps where field sources prevent adequate coverage. Vertical bars give 1.48 times the median absolute deviation of the comparison strips. Dashed lines show the means over $20''$--$60''$, $60''$--$90''$, and $90''$--$120''$. The upper axis uses 862~km~arcsec$^{-1}$, the mean projected scale for the two nights.\label{fig:tail_profiles}}
\end{figure*}

Rotating a narrow strip through this annulus gives PAs of $236^\circ$ for PS1 ($236^\circ$--$239^\circ$ in the individual images) and $234^\circ$ for UH88 ($233^\circ$--$235^\circ$). Subtracting a model point source leaves both directions unchanged. The inner tail lies closer to the antisolar direction ($232^\circ$ and $231^\circ$, respectively) than to the negative heliocentric velocity vector ($246^\circ$ on both nights, Figure~\ref{fig:tail_profiles}(a)).

We used the direction of the outer tail in the deeper UH88 images to measure the PS1 tail brightness. Between $20''$ and $60''$ the UH88 contrast peaks at PA $239.2^\circ$, within $1.2^\circ$ of the original UH88 estimate. Holding this PA fixed, we measure excesses of $0.083\pm0.013$ and $0.093\pm0.015~\mu$Jy~arcsec$^{-2}$ in PS1 and UH88, respectively (Figure~\ref{fig:tail_profiles}(b)). At the initially reported PS1 angle of $255^\circ$ \citep{obsBolin2013}, we measure $0.004\pm0.015~\mu$Jy~arcsec$^{-2}$ over the same interval. At $40''$ from 311P the two strips are already $11''$ apart.

Over $60''$--$90''$, only one of 256 UH88 comparison strips reaches the observed contrast of $0.044\pm0.016~\mu$Jy~arcsec$^{-2}$. The PS1 contrast of $0.055\pm0.019~\mu$Jy~arcsec$^{-2}$ exceeds all 77 comparison values but depends on the mask around a nearby star. We regard the PS1 extension as tentative.

We trace the UH88 tail to $\sim70''$ (60,000~km in projection), the midpoint of the last $20''$ interval in which the contrast is positive in all three exposures and the mean exceeds the field median by at least three times the scatter (Figure~\ref{fig:obs_discovery}(c)). At $60''$--$80''$ we measure $0.061\pm0.018~\mu$Jy~arcsec$^{-2}$, compared with $0.036\pm0.019~\mu$Jy~arcsec$^{-2}$ at $80''$--$100''$. The $80''$--$90''$ interval alone is indistinguishable from the sky on both nights.

Micheli and Tholen traced the tail to at least $90''$ at recovery. Averaging over $80''$--$160''$ suggests a continuation at PA $240.2^\circ$. Several field sources lie near this PA. Beyond $80''$, no individual $20''$ interval meets our criterion at either PA (Appendix~\ref{sec:obs_methods}). The $70''$ extent depends on our sensitivity, and we cannot locate its tip.

Both the PS1 and UH88 observations fall between the August 7 and 26 onset dates of tails D and E \citep[Table~3]{liu23}. Older dust could also contribute at this PA.

Within $3''$ of 311P (2590 and 2580~km), we measure $w=20.78\pm0.06$ and $r_{\rm SDSS}=20.75\pm0.05$~mag on August 15 and 16, respectively. The errors are statistical. We matched the point-spread function (PSF) to the motion in each exposure and scaled it to the light within $1''$. The residual accounts for 16.6\% of the $3''$ flux in PS1 and 17.3\% in UH88. Varying the stellar trail model gives 11\%--21\% for UH88 (Appendix~\ref{sec:obs_methods}).

Unresolved dust also contributes to the PSF normalization. For 3I/ATLAS we modeled the coma to isolate a possible nucleus signal in \textit{JWST}/MIRI images \citep{bolin3imiri}. For 311P we have an independent estimate of the nuclear magnitude, $H_V=19.14\pm0.02$ \citep{jewitt18}. Assuming a spectrally neutral nucleus, we predict $w=21.70$ and $r_{\rm SDSS}=21.61$~mag. Dust then accounts for 57\% and 55\% of the light. At a dust geometric albedo of 0.05, the scattering cross sections are $0.89\pm0.09$ and $0.81\pm0.07$~km$^2$, compared with $0.26$~km$^2$ in the resolved excess alone on each night. Spherical grains of radius $a_d=100~\mu$m and density $1000~{\rm kg~m^{-3}}$ give aperture masses of $1.2\times10^5$ and $1.1\times10^5$~kg. Both scale linearly with $a_d$.

The sunward half-width at half maximum exceeds the matched stellar value by $0.094''$ in PS1 and $0.143''$ in UH88. Subtracting the widths in quadrature gives projected scales of 276 and 431~km. If these measure the radiation-pressure turnaround distance \citep{bolin26N2,bolin3ispec}, the inferred ejection speeds for $100~\mu$m grains are 2.0 and 2.5~m~s$^{-1}$. Steady isotropic outflow at these speeds gives 0.059 and 0.068~kg~s$^{-1}$, respectively. The speeds scale as $a_d^{-1/2}$ and the mass loss rates as $a_d^{1/2}$. Neither profile shows a distinct turnaround edge.

\subsection{Limits on activity in the Gemini South images}\label{sec:activity}

We see no resolved tail in the median of the 40 GMOS-S $i$-band images registered on 311P (Figure~\ref{fig:gmos_stack}(d)). The sequence spans 2.04~hr. The brightest $20^\circ$ sector at $1.3''$--$5.3''$ shifted from PA $160^\circ$--$180^\circ$ to $120^\circ$--$140^\circ$ between halves of the visit. Of 461 artificial point sources in the stack, 100 matched or exceeded the peak sector brightness of 311P. We found no persistent direction at $4''$--$8''$ either (Appendix~\ref{sec:obs_methods}).

We measure $i_{\rm SDSS}=23.56\pm0.15$~mag within $2.24''$. In the $1.62''$--$2.16''$ annulus used for 1998~KY$_{26}$ \citep{bolin25ky}, corresponding to 2866--3821~km at 311P, the flux is $-0.002\pm0.073~\mu$Jy. The nominal $3\sigma$ limit is $0.220~\mu$Jy or a mean surface brightness $\mu_{i,{\rm SDSS}}>27.56$~mag~arcsec$^{-2}$. This annulus misses compact emission such as the dust that \citet{jewitt18} inferred from the $0.2''$--$0.4''$ profile in 2014 November.

For steady emission, negligible speed after escape, and acceleration by radiation pressure, the annular limits on dust production are 0.011, 0.035, 0.11, and 0.35~kg~s$^{-1}$ for grain radii of 1, 10, 100, and 1000~$\mu$m, respectively. For $100~\mu$m grains, the same model gives 0.065~kg~s$^{-1}$ on August 15 and 0.058~kg~s$^{-1}$ on August 16, both below the 2025 annular limit.

Restricting the search to a $20^\circ$ sector centered on the antisolar direction (PA $109^\circ$), we measure $-0.015\pm0.076~\mu$Jy at $1.3''$--$5.3''$. For a narrow antisolar tail we obtain $\dot M_d<0.017$~kg~s$^{-1}$ (nominal $3\sigma$) for $100~\mu$m grains released 16--33~days before the visit. A steady tail of this form at the inferred discovery rate would have been detectable. More dispersed or intermittent emission could have escaped detection.

\subsection{Reflectance spectrum and broadband colors}

\begin{figure*}[p]
\centering
\includegraphics[width=.807\textwidth]{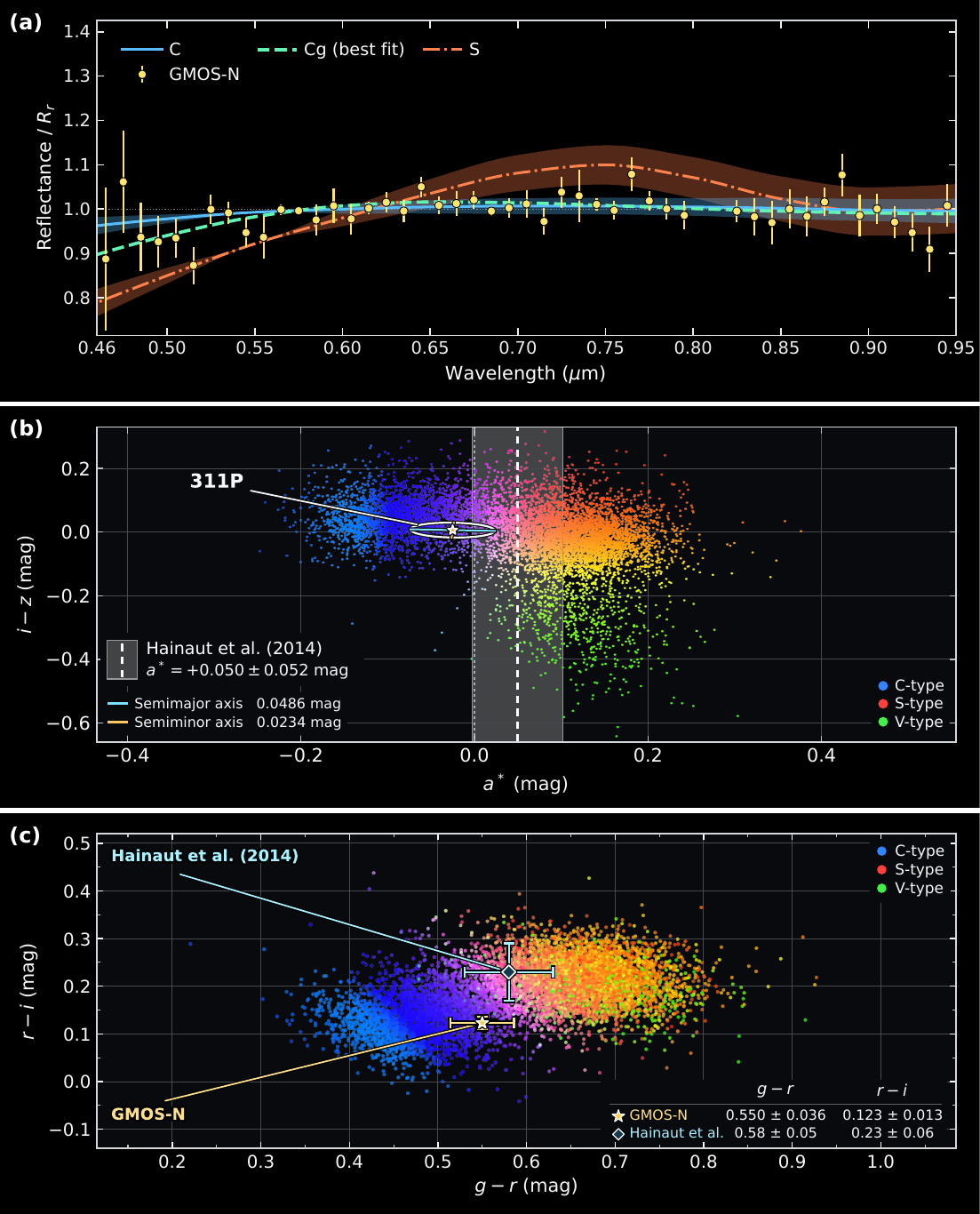}
\caption{(a) GMOS-N spectrum of 311P on 2024 January 3 UT. Yellow circles and error bars show reflectance relative to PS1 $r$ in 47 bins of 100~\AA\ from 0.460 to 0.950~$\mu$m, with a detector gap at 0.800--0.820~$\mu$m. Shading gives the $1\sigma$ dispersion about the Bus--DeMeo C (blue) and S (orange) means. The Cg template (dashed green), based on one asteroid, best fits the 28 continuum bins and $Y-J$ (Section~\ref{sec:reflect}). (b) The star marks the synthetic Sloan colors from all 53 GMOS-N bins through 1.010~$\mu$m. The joint 68.27\% ellipse (white) assumes Gaussian errors and a flat blue extrapolation. The cyan and gold semiaxes measure 0.0486 and 0.0234~mag. The dashed line and vertical gray band show $a^*=+0.050\pm0.052$~mag ($1\sigma$) from the colors of \citet{obsHainaut2014} (Section~\ref{sec:colors2013}). (c) The $g-r$ and $r-i$ colors from GMOS-N (star) and the 2013 September 30 photometry (diamond). Bars give $1\sigma$ errors in each color. Of the 8,544 comparison asteroids from the first SDSS Moving Object Catalog \citep{ivezic2002moc}, 8,541 fall within the axes in (b) and 8,542 in (c). We randomly offset only the SDSS markers by up to 0.005~mag per axis to separate coincident points. We color the SDSS asteroids by $a^*$ and $i-z$ \citep{parker2008colors}, as in our diagrams for 2020~CD$_3$ and 2024~PT$_5$ \citep{bolin20cd3,bolin25pt5}. Blue, red, and green mark the approximate C-, S-, and V-type loci.\label{fig:reflectance}}
\end{figure*}

\phantomsection\label{sec:reflect}Over 0.490--0.520~$\mu$m we measure $R_\lambda/R_r=0.907\pm0.028$ at an effective wavelength of $0.507\,\mu$m (Figure~\ref{fig:reflectance}(a)). Increasing noise near the GG455 cutoff limits the blue measurement. We fitted a straight line to 28 continuum bins centered between 0.465 and 0.835~$\mu$m, accounting for the covariance of the five bluest bins. The slope of $+0.91\pm0.50\%$ per $0.1\,\mu$m ($\chi^2_\nu=0.889$ for $\nu=26$) depends on the extraction aperture (Appendix~\ref{app:reflect}).

For the 19 bins redward of the detector gap (0.820--1.010~$\mu$m), $R_\lambda/R_r$ changes by $-0.031\pm0.019$ per $0.1\,\mu$m, assuming independent errors. At $1.6\sigma$, the slight downturn does not establish an absorption band near $1\,\mu$m.

We used all 53 GMOS-N bins to synthesize Sloan colors, as for (594913)~'Ayl\'o'chaxnim \citep{bolin22Av}. On the AB system we obtain $g-r=0.550\pm0.036$, $r-i=0.123\pm0.013$, and $i-z=0.006\pm0.016$~mag. Although the solar-weighted mean wavelength of $g$ is $0.4764\,\mu$m, one-third of its response falls shortward of our spectrum. There we adopted the mean reflectance of the six bluest bins (Appendix~\ref{app:reflect}). The uncertainty in $g-r$ dominates that of $a^*=0.89(g-r)+0.45(r-i)-0.57=-0.025\pm0.032$~mag \citep{ivezic2001colors}. The joint error ellipse crosses $a^*=0$ (Figure~\ref{fig:reflectance}(b)).

Keck/MOSFIRE photometry gives $Y=22.51\pm0.08$, $J=22.45\pm0.15$, and $Y-J=0.065\pm0.166$~mag (AB, using unrounded magnitudes). The solar-corrected ratio $R_Y/R_J=0.915$ (central 68\% interval 0.785--1.066) is independent of the adopted $r$ magnitude.

We fitted 24 Bus--DeMeo templates \citep{demeo09,pdsclass} to the 28 GMOS-N continuum bins and the MOSFIRE $Y-J$ color. With one free normalization ($\nu=28$), the three lowest reduced $\chi^2$ values are 0.520 (Cg), 0.696 (C), and 0.721 (Cgh), compared with 7.573 for S. At the GMOS-N wavelengths and with the same weights, the Cg, C, and S slopes are $+1.09$, $+0.64$, and $+7.94\%$ per $0.1\,\mu$m, respectively. We favor the C complex.

The $Y$ reflectance lies 4.1\% below the continuum interpolated between the optical shoulder at $0.731\,\mu$m and $J$ (Appendix~\ref{app:reflect}). The central 68\% interval for the depression ($-7.2\%$ to $+14.6\%$) includes zero. We cannot determine the depth or center of a possible band.

\subsection{Nucleus size and albedo}\label{sec:size}

\citet{jewitt18} obtained a mid-light nuclear magnitude $H_V=19.14\pm0.02$ and a radius of $190\pm30$~m for $p_V=0.29\pm0.09$. We retain their phase correction ($G=0.25$) and adopt $p_V=0.050$, the median for nine Bus--DeMeo C types measured by NEOWISE \citep[Table~1]{mainzer11}. This gives $D=(1329~{\rm km})10^{-H_V/5}/\sqrt{p_V}=0.883$~km. Varying $p_V$ by the sample dispersion of 0.006 gives 0.835--0.941~km. The C-complex median $p_V=0.058$ gives 0.820~km. Both estimates exceed the 0.32--0.585~km diameter range considered by \citet{zhangConcept21} for the mission.

Substituting the total comet magnitude $M_1=19.3\pm0.6$ from JPL Horizons solution 55 (2026 November 17) \citep{jpl311P} for $H_V$ would give $D=0.82$~km at $p_V=0.05$. Since $M_1$ can include coma light, we adopt the nuclear magnitude and $R=442$~m. For five C-type asteroids with fractional density uncertainties below 20\%, \citet[Table~3]{carry12} gives a mean bulk density of $1.33\pm0.58~{\rm g\,cm^{-3}}$. In the absence of a density measurement for 311P, we consider $\rho=1$ and $2~{\rm g\,cm^{-3}}$ for the spin analysis.

Archival Wide-field Infrared Survey Explorer (WISE) images \citep{wise10} provide an independent check on the adopted size. At $12~\mu{\rm m}$ we find a tentative W3 signal of $376\pm120~\mu{\rm Jy}$ (S/N $=3.14$, Figure~\ref{fig:w3stack}, left). If the nucleus supplies all of this flux, a diameter of 0.883~km requires a beaming parameter $\eta=2.56$ in the Near-Earth Asteroid Thermal Model \citep[NEATM,][]{neatm98}. A flux $1\sigma$ higher would require $\eta=2.08$ (Appendix~\ref{app:thermal_w3}, Figure~\ref{fig:eta_gamma}, right). A single band cannot determine both $D$ and $\eta$, so we retain the albedo-based diameter of 883~m.

\subsection{Rotation of 311P}\label{sec:spin311}\label{sec:obs_rotation}
We combined the 72 APO measurements with 87 from HST/WFC3, 70 from VLT/FORS2, 59 from NTT/EFOSC2, 40 from GMOS-S and 20 from MORIS. The 26 visits in 2013--2025 yielded 28 light curves, including three HST filters on 2013 November 13. We weighted all 348 points equally and fitted each curve's normalization separately. A mutual event could account for the deep minimum on 2015 March 19 \citep{jewitt18}. We excluded six points from 16:55 to 18:55 UT and kept the other 14.

\begin{figure*}[p]
\centering
\includegraphics[trim=0 9bp 0 21bp,clip,width=.90\textwidth]{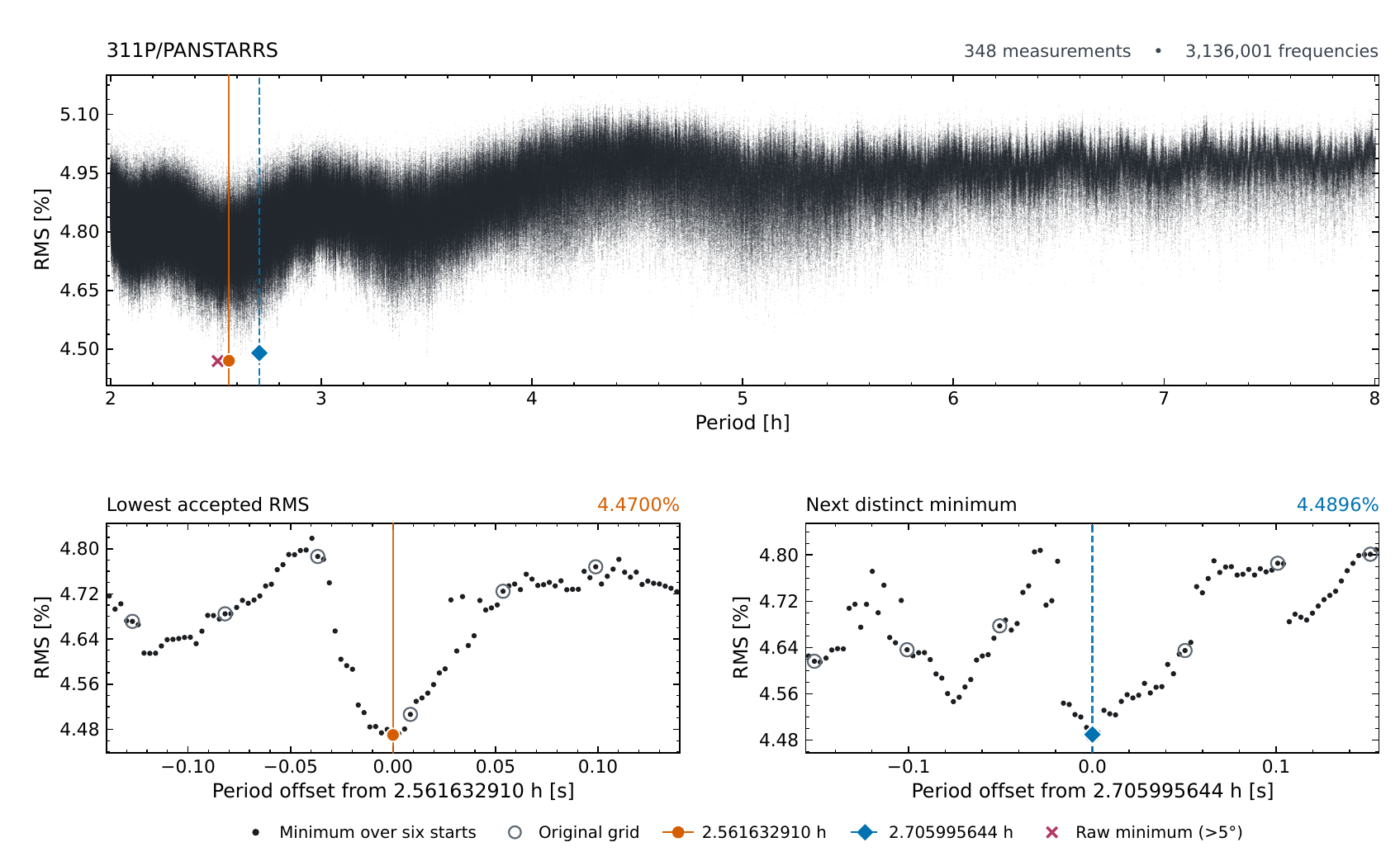}
\caption{Uniform frequency search using all 348 measurements. Black points show the minimum RMS over six starting poles before screening. The orange circle (2.561632910~hr) and blue diamond (2.705995644~hr) mark the two lowest distinct minima passing the $5^\circ$ inertia-axis check. The red cross at 2.508510267~hr marks the unrestricted minimum, which fails this check. The lower panels show period offsets in seconds from the two minima. Open circles mark frequencies on the original coarse grid.}\label{fig:period311}
\end{figure*}

We used the convex inversion software from the Database of Asteroid Models from Inversion Techniques (DAMIT) \citep{spinKT01,spinKTM01,spinDAMIT10,spinHanus11}. For our nominal fits we required the spin axis to lie within $5^\circ$ of the principal axis of maximum inertia of a homogeneous nucleus (Appendix~\ref{app:spin}). The original uniform grid of 196,001 frequencies favored 2.705995644~hr. Adding 15,938 frequencies shifted the minimum to 2.56~hr, where it remained after local refinement. We resampled 2--8~hr at 16 times the original density with 3,136,001 equally spaced frequencies (Figure~\ref{fig:period311}). After screening, trial B at 2.561632910~hr gave the lowest root-mean-square (RMS) residual, 4.46998\%, at an offset of $4.86^\circ$. The next distinct minimum, at 2.705995644~hr, gave 4.48963\%. The difference before rounding was 0.01964 percentage points. The unrestricted minimum at 2.508510267~hr had an offset of $\sim32^\circ$. Two other passing fits gave 4.4991\% at 2.508503495~hr and 4.6804\% at 3.763323437~hr. Extra digits identify the fixed trials.

On the uniform $16\times$ grid, trial B also gave the lowest RMS for all 348 measurements at $3^\circ$, $7.5^\circ$ and $10^\circ$ (Table~\ref{tab:anglelimits}). Tightening the limit from $5^\circ$ to $3^\circ$ shifted the preferred pole from Family~I at $(340.3^\circ,-36.0^\circ)$ to Family~II at $(157.5^\circ,-58.7^\circ)$ and increased the RMS to 4.47487\%. Figure~\ref{fig:observatorycurves} in Appendix~\ref{app:spin} compares all 28 light curves, grouped by observatory, with the nominal Family~I model in elapsed time.

In the joint fits, HST favors 2.56~hr, APO and IRTF favor 2.706~hr, NTT and Gemini South favor 2.51~hr, and the VLT favors 3.76~hr. The 3.76 and 2.51~hr periods are nearly in a $3:2$ ratio. Imposing that ratio increased the residuals.

We repeated the uniform search with each telescope omitted in turn (Appendix~\ref{sec:omissions}). At $5^\circ$ only the search without NTT favored 2.56~hr. Without HST, all four limits favored 2.66043~hr. For this subset the minimum RMS at $5^\circ$ was 4.88840\% at 2.660434384~hr for the 261 remaining measurements. Refitting the pole and shape to all 348 points at these six $5^\circ$ periods gave no improvement over B.

The six telescope omissions selected 14 different grid periods across the four inertia-axis limits. Trial B gave the lowest RMS among these periods at every limit on the full sample. At $5^\circ$ the joint RMS was 4.46998\% at B and 4.58515\% at 2.660434384~hr. Trial B fit 11 of the 14 HST visits better. Omitting one HST visit at a time, we refitted the pole and shape at these two fixed periods. At $5^\circ$, B gave the lower RMS in all 14 comparisons.

When we searched 2--8~hr for the same 14 omissions at $5^\circ$, 12 searches favored 2.56~hr. Eight gave the minimum at B and four at an adjacent grid frequency. Omitting 2013 December 31 or 2014 February 11 favored 2.706~hr. Across the four inertia-axis limits, the 14 visit omissions selected 11 grid periods. We refitted the pole and shape at each period using all 348 measurements. Trial B gave the lowest RMS at all four limits (Table~\ref{tab:anglelimits}). At $7.5^\circ$, the next distinct minimum on the full grid was a prograde solution at 2.668317915~hr.

\begin{figure*}[p]
\centering
\includegraphics[trim=0 3bp 0 2bp,clip,width=.942\textwidth]{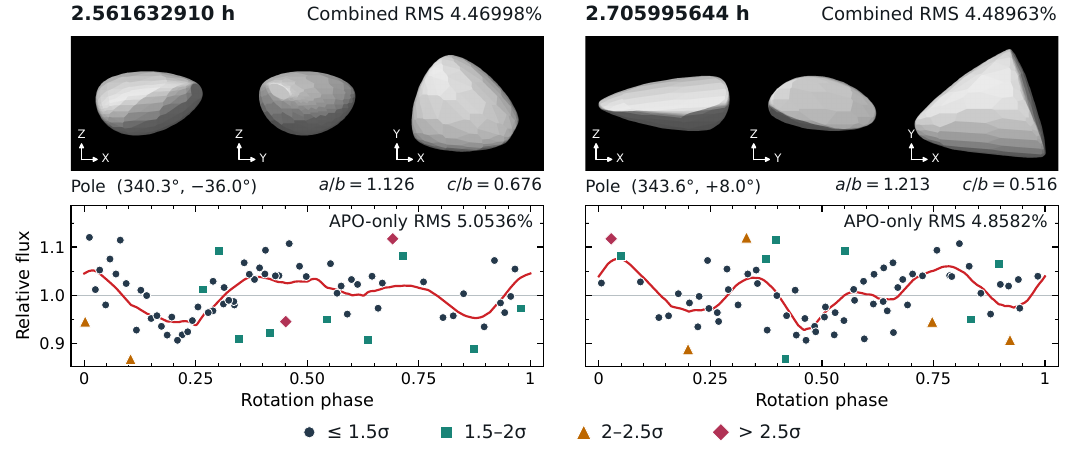}
\caption{Convex models at the two lowest distinct minima passing the $5^\circ$ test in Figure~\ref{fig:period311}. We show two equatorial views and a polar view at equal volume and scale, the ecliptic pole $(\lambda,\beta)$ and the inertia-equivalent axis ratios. The red curves show the joint fits at the mean APO geometry. The RMS uses the individual observing geometries for all 348 measurements (top) and for APO alone (bottom). The 2.706~hr model better fits the bright points near phase 0.05 at right, but the decrease in HST RMS from 2.73\% to 2.19\% favors 2.56~hr overall. Symbols show absolute standardized residuals from separate predictions fitted without APO (Appendix~\ref{sec:clip348}). The $1.5\sigma$, $2\sigma$ and $2.5\sigma$ cuts retain 59, 68 and 70 points at left and 60, 67 and 71 at right. Blue circles pass all cuts, teal squares pass the two looser cuts, orange triangles pass only at $2.5\sigma$ and magenta diamonds pass none. All six selections favor 2.56~hr on the uniform grid at $5^\circ$.}\label{fig:spin311}
\end{figure*}

A separate off-grid fit at exactly 2.561632000~hr gave 4.4685\% (trial A, Appendix~\ref{sec:bootstrap}), 0.0212 percentage points below the 2.705995644~hr fit. Figure~\ref{fig:spin311} compares B with the 2.706~hr model.

Starting at B and resampling within the reconstructed light curves, we obtained a median $P=2.561634^{+0.000003}_{-0.000002}$~hr (Appendix~\ref{sec:shape}). The interval describes only this minimum.

We used all 72 APO measurements in the primary fit and bootstrap. For the clipping tests, five predictions from the other 276 measurements defined 15 APO selections (Appendix~\ref{sec:clip348}). On the uniform grid at $5^\circ$, the best period fell in 2.55--2.58~hr for 10 of 15 selections, four of five at $2.5\sigma$, four at $2\sigma$ and two at $1.5\sigma$ (Table~\ref{tab:anglelimits}). All six selections based on the 2.561632126 and 2.705995644~hr predictions favored 2.56~hr. Before screening, only the 59-point selection at $1.5\sigma$ from the 2.561632126~hr prediction favored 2.56~hr.

\section{Discussion and Conclusions}
\subsection{The visible spectrum and the S-like colors in 2013}\label{sec:colors2013}

On 2013 September 30, \citet[Table~2]{obsHainaut2014} measured $g'-r'=0.58\pm0.05$ and $r'-i'=0.23\pm0.06$~mag in a $3''$ diameter aperture. In Figure~\ref{fig:reflectance}(c) their colors lie toward the S-type locus and our synthetic GMOS-N colors toward the C-type locus. The 2013 colors are redder by $0.030\pm0.062$~mag in $g-r$ ($0.5\sigma$) and $0.107\pm0.061$~mag in $r-i$ ($1.7\sigma$). The latter contributes 0.048~mag to the $0.075\pm0.061$~mag offset in $a^*$ (Section~\ref{sec:reflect}). We derive $a^*=+0.050\pm0.052$~mag for 2013, neglecting the unreported covariance between the two colors sharing $r'$. This differs from our $a^*=-0.025\pm0.032$~mag by only $1.2\sigma$ (Figure~\ref{fig:reflectance}(b)).

In Gemini North and APO images of C/2025~K1 (ATLAS), \citet{ingebretsen27K1} found that fragments A and C had nearly the same $r-i$ as 311P in 2013 ($\simeq0.2$~mag) but a bluer $g-r$ ($\simeq0.35$~mag). Dust may have contributed to the 2013 photometry of 311P, and the phase angle changed from $13.8^\circ$ to $27.6^\circ$. The colors do not require a change in the surface of 311P.

Between 0.52 and 0.75~$\mu$m the spectrum of 311P is nearly flat, whereas the mean S spectrum rises steeply. To compare $Y-J$ with the classes tabulated for VISTA by \citet{popescu2018movis}, we computed the C, Cg, and S colors through the MOSFIRE filters (Appendix~\ref{app:reflect}). The predicted C and S colors differ by 0.117~mag, less than our 0.166~mag measurement uncertainty.

Our GMOS-N spectrum ends at $1.010\,\mu$m and the MOSFIRE $Y$ and $J$ measurements were obtained 47~days later. The 0.45--1.60~$\mu$m channel of the \textit{Tianwen-2} imaging spectrometer \citep{he25,heVIRIS26} spans both sides of a possible $1\,\mu$m band. A spectrum of a single surface region could reveal a recovery in reflectance beyond $1\,\mu$m at a fixed rotational phase.

\subsection{311P in the inner main belt}
\begin{figure*}[t]
\centering
\includegraphics[width=.98\textwidth]{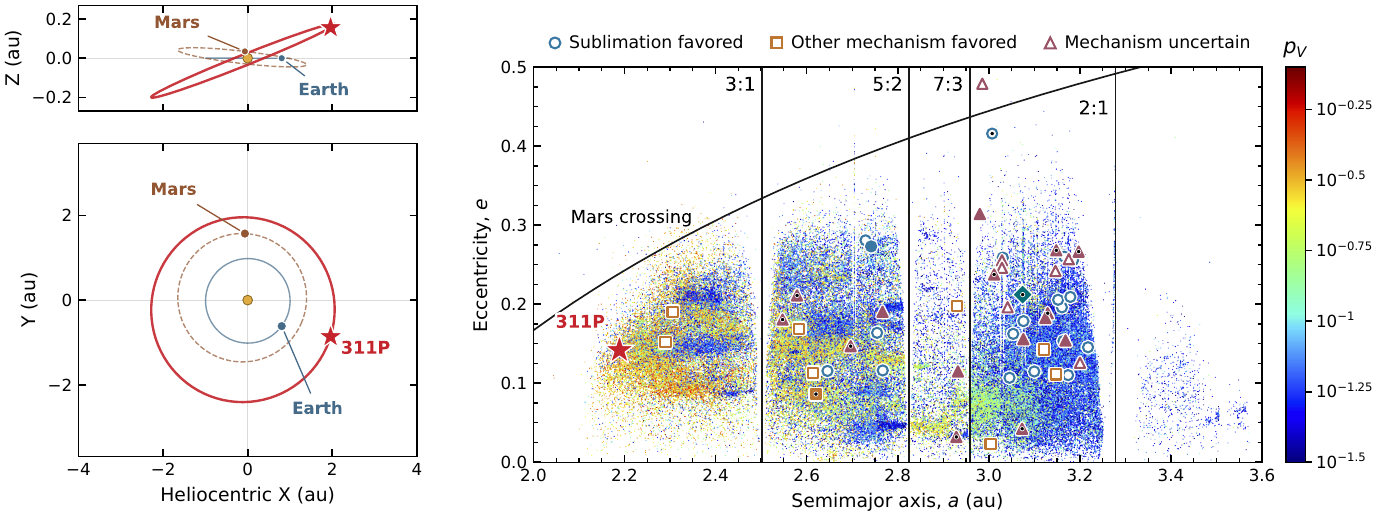}
\caption{\textit{Left.} Heliocentric orbits and positions of 311P (star), Earth and Mars on 2013 August 15 from JPL Horizons. In J2000 ecliptic coordinates the $X$--$Z$ projection (top) has an expanded vertical scale and the $X$--$Y$ projection (bottom) has equal scales. \textit{Right.} Proper semimajor axes and eccentricities of 120,060 numbered asteroids from AstDyS, colored by NEOWISE visible geometric albedo $p_V$ on a logarithmic scale \citep{mainzer19}. The red star marks 311P. The other large symbols identify 51 active objects, with colors independent of albedo. Circles indicate a likely contribution from sublimation, possibly in combination with rotation as in P/2013 R3. Squares mark objects for which another mechanism is favored. Triangles denote an uncertain mechanism. The classifications follow \citet{Jewitt2022MBCscometsIII} with updates through 2026 October 12. Filled symbols mark activity first reported since 2022. The diamond identifies P/2026 N2 \citep{McLeod2026N2MPEC,bolin26N2}. A central black dot marks objects plotted using osculating elements because proper elements were unavailable. Vertical lines mark mean-motion resonances with Jupiter. Along the curve, the perihelion distance equals the aphelion distance of Mars.\label{fig:orbit}}
\end{figure*}

At discovery 311P had osculating elements $a=2.189$~au and $e=0.115$. Its proper elements are $a_{\rm p}=2.189020$~au, $e_{\rm p}=0.141820$ and $\sin i_{\rm p}=0.094563$ ($i_{\rm p}=5.43^\circ$) \citep{xin24}. All 19 objects in Figure~\ref{fig:orbit} for which sublimation likely contributes to mass loss have larger semimajor axes.

\citet{jewitt13} associated 311P with the predominantly S-type Flora family and \citet{hsieh18} linked it to the proposed Behrens family. The groups overlap (Appendix~\ref{app:family311}). In backward integrations of 25 Behrens candidates over 20~Myr, \citet{xin24} found no convergence of their nodal and perihelion longitudes.

The ranges of $a_{\rm p}$, $e_{\rm p}$ and $\sin i_{\rm p}$ for Flora, Behrens and two C-complex families, New Polana and the proposed primordial family, all include 311P \citep{walsh13,delbo17,athana22}. At $D=0.883$~km, 311P lies within the extrapolated V-shapes of Flora and both C-complex families in $a_{\rm p}$ and $1/D$ \citep{bolin17v,bolin18size}.

The nearly neutral GMOS spectrum of 311P favors an origin in a C-type family (Figure~\ref{fig:reflectance}). The ratio of median reflectances at 0.70--0.75 and 0.52--0.57~$\mu$m is 1.02 for 311P and 1.24 for the S-type asteroid (1651)~Behrens \citep{xu95,neese17,xu20spec}. 311P could be an interloper in Flora or Behrens.

The proper eccentricity of 311P (0.1418) is close to the median proper eccentricities of both the primordial (0.1458) and New Polana (0.1459) families. Its proper inclination of $5.43^\circ$ is closer to the median of the primordial family ($5.18^\circ$) than to that of New Polana ($3.21^\circ$). We therefore slightly favor an origin in the proposed primordial family, although both origins remain possible.

At our nominal period of 2.56~hr, both trial B poles give retrograde rotation, with obliquities of $130.3^\circ$ and $144.4^\circ$ (Appendix~\ref{sec:shape}). Of the 46 primordial family candidates studied by \citet{athana22}, 31 rotate retrograde. Either pole would give inward diurnal Yarkovsky drift, consistent with the location of 311P on the inner wings of both families \citep{hanus13poles,vok15}. Initial ejection velocities also contribute to the V-shapes \citep{bolin18vel}, and the spin direction remains uncertain at 2.706~hr (Appendix~\ref{sec:bootstrap}). The prograde solution at 2.668318~hr would reverse the direction of the diurnal drift, so the drift inferred from the light curves depends on the adopted period.

All 100 clones of 311P integrated by \citet{xin24} under gravity alone remained in the main belt for 100~Myr. When \citet{xinThermal24} included thermal recoil, escape from the local resonances depended on the assumed surface properties.

P/2026 N2 lies in the outer belt at $a=3.07$~au \citep{bolin26N2}. Its orbit, nearly neutral colors and the persistence of dust close to the nucleus favor sublimation. In 311P, a succession of short-lived ejections can account for the visibility of dust over several months \citep{jewitt15,liu23}. The small semimajor axis of 311P alone does not rule out sublimation.

The location of 311P in the inner belt also influenced its selection for \textit{Tianwen-2} \citep{zhang26}. \citet{wangTransfer26} considered transfers to 311P using an Earth gravity assist after sample return. To predict the position of 311P for the rendezvous, \citet{yang25} fitted its orbit to ground- and space-based astrometry spanning 2005--2021.

\subsection{Rotation and episodic mass loss}\label{sec:spin}

At 2.56~hr, 311P would have completed 2.13 rotations during our 5.45~hr APO sequence. Both this period and 2.706~hr allow about two rotations in the 5.4~hr HST sequence, yet only one deep minimum occurred. A mutual event could recur less frequently, although the single dip does not establish binarity \citep{jewitt18}. Dust remaining in the aperture over several rotations could have diluted the modulation of 311P in 2013 \citep{obsHainaut2014}. Dust also dominated the scattering cross section in our HST photometry of interstellar comet 2I/Borisov, making its rotation period difficult to measure. Assuming that a jet originated near a rotational pole, we used the change in its position angle with viewing geometry to constrain the spin axis of 2I/Borisov \citep{bolin2irot}. For 311P, we fitted the light curves at different viewing and illumination geometries to constrain the pole and shape simultaneously.

For Gault, \citet{purdum21Gault} resolved a fainter secondary maximum on several nights in 17~hr of quiescent photometry, supporting a double-peaked period of $2.49\pm0.07$~hr. For 2024~YR$_4$, the dominant period of $\sim586$~s in our GMOS-S light curve was nearly half the 1168~s sidereal period derived from 42~days of photometry \citep{bolin25yr4}. We cannot identify two distinct maxima per rotation for 311P.

The original coarse grid sampled 2.705995644~hr directly (Figure~\ref{fig:period311}, lower right). Its closest sample to trial B differed by only 0.00847~s in period, enough to accumulate a phase difference of 0.038 cycle over 4364.94 days. Even before the inertia check, the best fit at that coarse sample had an RMS of 4.50648\%. The grids starting at $0.5~\mathrm{hr}^{-1}$ favored 2.706~hr at the original and twice the original density. At four times the original density and finer, every grid origin we tested favored 2.56~hr after screening. We therefore recover the 2.56~hr minimum without concentrating trial periods near it. The $4.86^\circ$ inertia-axis offset of trial B lies close to our adopted limit.

At $5^\circ$, the closest distinct minimum in RMS for the full sample is at 2.706~hr. In the four-period bootstrap at $5^\circ$, 2.51~hr was the most frequent alternative. Among draws with passing fits at all four periods, 2.56~hr gave the lowest RMS in 38 of 64 draws within light curves and 55 of 82 by visit. The corresponding counts at 2.51~hr were 13 and 18, compared with 10 and 8 at 2.706~hr and 3 and 1 at 3.76~hr (Appendix~\ref{sec:bootstrap}). Two maxima per rotation at 2.51~hr would recur at nearly the same interval as three at 3.76~hr.

When both B and 2.705995644~hr passed, B fit better in 74 of 97 draws within curves and 93 of 105 by visit, allowing any pole (Appendix~\ref{sec:bootstrap}). These counts measure the stability of the fixed-period ranking.

The 2.56~hr minimum persists across all four inertia-axis limits for the full sample, but its ranking depends on telescope coverage. At $5^\circ$, B fit better than the fixed 2.705995644~hr trial in five of the six subsets, the exception being the one without Gemini South. Allowing the period to vary within 2.55--2.58 and 2.69--2.72~hr favored the shorter interval in three subsets. Only the subset without NTT had its global minimum there. Without HST, the 2.66~hr alternative outperformed both intervals at every limit (Table~\ref{tab:anglelimits}). Restoring HST and refitting B and 2.660434384~hr at $5^\circ$ favored B by 0.11516 percentage points in RMS before rounding (Appendix~\ref{sec:omissions}).

In the joint fits, the HST RMS decreased from 3.3376\% at 2.660434384~hr to 2.1940\% at B. This outweighed the increase from 4.9314\% to 5.0036\% for the 261 ground-based measurements. Even after omitting the entire 2015 March 19 visit, B fit the remaining 334 measurements better. The offset at B was $4.96^\circ$ on the standard mesh and $5.07^\circ$ on the support-plane mesh, on opposite sides of our $5^\circ$ limit. Three visits, on 2013 December 31, 2015 March 19 and 2015 July 27, accounted for 54.4\% of the net decrease in the HST sum of squared residuals. Omitting all three reduced the difference between the refits to 0.01929 percentage points.

When we searched 2--8~hr after omitting each HST visit in turn, the minimum fell in 2.55--2.58~hr for 13, 12, 7 and 7 of the 14 omissions at $3^\circ$, $5^\circ$, $7.5^\circ$ and $10^\circ$, respectively (Table~\ref{tab:anglelimits}). For example, without the 2013 November 13 visit, the fit at 2.660295~hr had a lower RMS than the best fit near 2.56~hr (4.47364\% versus 4.50638\%). Its $5.95^\circ$ offset excluded it at $5^\circ$ but admitted it at both larger limits.

Restoring the omitted visits reversed both preferences for 2.706~hr at $5^\circ$. Relative to the better of these two fits, B reduced the HST RMS from 2.735\% to 2.194\%, outweighing the increase from 4.938\% to 5.004\% for the ground-based data. The omissions share most of their measurements, so the counts measure sensitivity to visit selection and cannot establish an independent detection.

At $7.5^\circ$, the prograde 2.668317915~hr model fit the ground-based measurements slightly better than B (4.969\% versus 5.004\% RMS), but B fit the HST measurements better (2.194\% versus 2.458\%). The joint RMS was 4.46998\% at B and 4.47536\% at 2.668317915~hr, a difference of only 0.00537 percentage points before rounding (Table~\ref{tab:anglelimits}). The prograde model's $6.07^\circ$ offset exceeds the nominal $5^\circ$ limit. At the adjacent grid frequency, 2.668318767~hr, one start passed at $5^\circ$ with an RMS of 4.49432\%. The best prograde fit at 2.668317915~hr has pole $(343.2^\circ,+25.4^\circ)$, $a/b=1.181$ and $c/b=0.557$. Its pole lies $61.5^\circ$ from the preferred pole at B. The RMS difference alone gives little leverage on the sense of rotation.

Tightening the limit to $3^\circ$ moved the preferred pole at B from Family~I to Family~II. At $10^\circ$ the 2.508505752~hr fit came within 0.00497 percentage points of B in RMS (Table~\ref{tab:anglelimits}). Without screening, a different 2.51~hr fit led at an offset of about $32^\circ$.

We refitted the same bootstrap samples at three fixed periods, 2.561632910~hr (trial~B), 2.508506~hr and 2.668318~hr (Appendix~\ref{sec:matched}). At each of the four inertia-axis limits, the 2.56~hr period gave the lowest RMS more often than either alternative under both resampling schemes. Its lead was narrowest at $10^\circ$. Among draws with passing fits at all three periods at this limit, trial~B led in 52 of 120 draws within light curves (43.3\%) and 79 of 140 by visit (56.4\%). It also led at each limit for the same 24 within-curve and 46 whole-visit draws that qualified at all four limits (Table~\ref{tab:matchedcuts}).

Clipping the APO light curve made the ranking more sensitive to the angular limit. The global minimum fell in 2.55--2.58~hr in 10, 10, 4 and 2 of the 15 searches at $3^\circ$, $5^\circ$, $7.5^\circ$ and $10^\circ$, respectively (Table~\ref{tab:anglelimits}). Requiring less than one cycle of drift from B over the observing span reduced the last two counts to two and one. The selections overlap and depend on the predicted light curve, so these counts cannot give an independent detection probability.

The two 3.763323437~hr predictions illustrate how clipping can remove discrepancies caused by the model itself. Their RMS values without APO differ by only 0.00320 percentage points. Yet the second prediction has a deeper minimum 3~hr into the APO sequence and all 11 measurements it rejects at $2.5\sigma$ are brighter than predicted. At $1.5\sigma$ the two predictions retain 54 and 49 APO measurements and give minima at 2.508503 and 3.586378~hr, respectively.

The sense of rotation depends on the period. At the nominal $5^\circ$ limit, trial B gave retrograde rotation in 125 of 129 passing fits within light curves and 122 of 129 by visit (obliquity $>90^\circ$). At 2.705995644~hr the corresponding counts were 58 of 117 and 53 of 131. Despite the $86.4^\circ$ obliquity of the full-sample fit, the spin direction at 2.706~hr remains unresolved.

Both full-sample poles passing at 2.668318~hr and $7.5^\circ$ are prograde. At this limit B gave a lower RMS than 2.668318~hr in 82 of 118 paired draws within light curves (69.5\%) and 89 of 133 by visit (66.9\%). At each limit B fit better in a majority of paired draws against each alternative under both schemes. All 16 central 68\% intervals for the paired RMS differences include zero (Table~\ref{tab:matchedpairs}).

At $7.5^\circ$, 143 of 148 passing visit draws at B were retrograde and 124 of 144 at 2.668318~hr were prograde. The fitted pole lay within $20^\circ$ of either full-sample pole at its own period in 115 of 148 draws at B and 60 of 144 at 2.668318~hr. This radius measures separation on the sky, independently of the inertia-axis limit within each shape. The full-sample ranking and matched comparisons favor 2.56~hr as the leading candidate. The small RMS differences and sensitivity to telescope coverage leave 2.51, 2.668318, 2.706 and 3.76~hr viable, along with 2.66043~hr from the search without HST. The fractions of draws measure the stability of the ranking and cannot assign probabilities to the periods.

Trials A--C sample one minimum near 2.56~hr. Trial C at 2.561631341~hr was selected without NTT and refitted to the full data set. At each trial the two best passing fits have retrograde poles near $\lambda=340^\circ$ (Family~I) and $156^\circ$ (Family~II). At $5^\circ$, Family~I fits better at A and B and Family~II at C. The corresponding inertia-equivalent ellipsoids ($a\geq b\geq c$) span $a/b=1.100$--1.126 and $c/b=0.434$--0.676 for the three preferred fits.

For the separate comparison of the two retrograde families at $5^\circ$, we took the best fit in each draw across A--C within $20^\circ$ of each ecliptic pole. This matching radius is independent of the $5^\circ$ inertia-axis limit applied to each shape. Family~I gave the lower RMS in 53 of 89 draws within light curves and 53 of 83 whole-visit draws. The median differences, $\mathrm{RMS}_{\rm II}-\mathrm{RMS}_{\rm I}$, were $+0.0063$ and $+0.0091$ percentage points, respectively. Both central 68\% intervals include zero. Either pole remains viable. The 128 within-curve draws recovering either pole gave $a/b=1.12\pm0.03$ and $c/b=0.56^{+0.09}_{-0.10}$. The polar thickness remains poorly constrained (Table~\ref{tab:families256}).

Similar axis ratios recur at different periods. At the 2.508503495~hr trial used in the four-period comparison, the equatorial ratio, $a/b=1.109$, nearly matches that of Family~II at trial B (1.110), while the polar ratio, $c/b=0.674$, nearly matches that of Family~I (0.676). The 2.706 and 3.76~hr models differ most in equatorial elongation, with $a/b=1.213$ and 1.038, respectively. Under both resampling schemes the central 68\% intervals for each ratio overlap across all four periods.

Both models in Figure~\ref{fig:spin311} appear roughly triangular in polar view, as do the models for the second pole at B and the 2.51 and 3.76~hr periods. We retain degree and order three, the simplest spherical harmonic expansion tested, for all four periods. After the inertia check, 2.56~hr gives the lowest RMS at every degree from three through six (Appendix~\ref{sec:shape}). Adding harmonics lowers the residuals at 2.56~hr, but the preferred pole switches between the two families. At 2.706~hr the threefold variation in the polar radius decreases from 22\% to 3\% of the mean radius. With the Family~I pole as input, 4 of 48 noisy realizations of a smooth ellipsoid gave a threefold variation at least as large as we recovered for 311P at degree three. The light curves admit both retrograde poles at 2.56~hr and do not uniquely determine the shape or establish a triangular cross section.

\par We adopt 2.56~hr (trial B) as the nominal sidereal period for estimating the rotational stability, cohesion and spin evolution of 311P. Following \citet[Equation~(2)]{jewitt15IV}, we calculate the period $P_{\rm c}$ at which gravity balances centrifugal acceleration at the equator of a sphere and the density $\rho_{\rm eq}$ for balance at spin period $P_{\rm spin}$,
\begin{equation}
P_{\rm c}=\left(\frac{3\pi}{G_{\rm N}\rho}\right)^{1/2},\qquad
\rho_{\rm eq}=\frac{3\pi}{G_{\rm N}P_{\rm spin}^2},
\label{eq:gravity}
\end{equation}
where $G_{\rm N}$ is the gravitational constant and $\rho$ is the bulk density of the nucleus \citep{pravec00}. For $\rho=1$ and $2~{\rm g\,cm^{-3}}$, $P_{\rm c}=3.30$ and 2.33~hr, respectively. At 2.56~hr, $\rho_{\rm eq}=1.66~{\rm g\,cm^{-3}}$. At the lower density of $1~{\rm g\,cm^{-3}}$, centrifugal acceleration exceeds equatorial gravity by 66\%. At $2~{\rm g\,cm^{-3}}$, a grain retains 17\% of its nonrotating weight. At 2.706~hr, $\rho_{\rm eq}=1.49~{\rm g\,cm^{-3}}$. Only for bulk densities between 1.49 and $1.66~{\rm g\,cm^{-3}}$ would the two periods give opposite directions of effective acceleration at the equator of a sphere.

At $1~{\rm g\,cm^{-3}}$, the effective acceleration at the equator reverses direction between the 2.51 and 3.76~hr solutions, from outward to inward. At $2~{\rm g\,cm^{-3}}$, the fraction of the nonrotating weight, $1-\rho_{\rm eq}/\rho$, is 0.13 at 2.51~hr, 0.26 at 2.706~hr and 0.62 at 3.76~hr. A grain would weigh 4.6 times as much at 3.76~hr as at 2.51~hr despite the nearly identical spacing of brightness maxima.

Detachment need not lead to escape. For $R=442$~m (Section~\ref{sec:size}) and a 2.56~hr period, the equatorial speed of $0.301~{\rm m\,s^{-1}}$ falls below the escape speeds of 0.331 and $0.467~{\rm m\,s^{-1}}$ for the two densities. By equating modeled dust speeds of 0.02--0.05~m~s$^{-1}$ with the escape speed, \citet{moreno14} inferred radii of 15--65~m for densities of 1--3~g~cm$^{-3}$. If the sunward widths in the PS1 and UH88 images measure turnaround distances, the corresponding speeds of 2.0--2.5~m~s$^{-1}$ for $100\,\mu$m grains exceed our escape speeds by factors of $\sim6$--8 and $\sim4$--5 at $\rho=1$ and $2~{\rm g\,cm^{-3}}$, respectively.

We integrated the centrifugal and gravitational forces over one hemisphere of a uniform sphere \citep{davidsson99}. Dividing the component normal to a plane through the spin axis by $\pi R^2$ gives the mean stress across that plane, with tension positive,
\begin{equation}
\overline{\sigma}=\frac{\rho R^2}{4}\left[\left(\frac{2\pi}{P_{\rm spin}}\right)^2-\frac{4\pi G_{\rm N}\rho}{3}\right].
\label{eq:stress}
\end{equation}
At 2.56~hr and $\rho=1~{\rm g\,cm^{-3}}$, holding the two halves together requires $9.0$~Pa of mean tensile stress. At $\rho=2~{\rm g\,cm^{-3}}$, self-gravity supplies 54.6~Pa of compression, of which rotation offsets 45.3~Pa. The net stress is compressive ($-9.3$~Pa), so this plane requires no tensile strength at the higher density. Regolith can still slide where the slope relative to the local equipotential exceeds the angle of repose \citep{scheeres15Slides}.

The stress in Equation~\ref{eq:stress} scales as $R^2$ at fixed density and spin rate \citep{Jewitt2022MBCscometsIII}. In a binary, $R$ would refer to the spinning component, neglecting its companion's gravity.

The 25 large superfast rotators studied by \citet{chang22sfr} have periods of 0.48--1.95~hr. The rapid sky motion of small near-Earth asteroids makes them detectable as streaks in Zwicky Transient Facility images \citep{ye19ZStreak}. From brightness variations along streaks in Canada--France--Hawaii Telescope images, we measured rotation periods of tens of seconds for three 10~m-scale asteroids \citep{bolin24streak}. Even bodies the size of 311P can rotate in minutes. \citet{greenstreet26sfr} identified 19 superfast rotators in the Rubin First Look data, including 2025~MN$_{45}$ ($P=1.88$~min). One of the 66 superfast rotators in the Rubin Data Preview~2 sample of \citet{vavilov26sfr}, the C-type asteroid 2025~AG$_{16}$, has nearly the same estimated diameter as 311P (0.94~km for $p_V=0.047$) and a period of 7.43~min. At equal density the ratio of centrifugal acceleration to equatorial gravity for a sphere is $\sim430$ times as large at 7.43~min as at 2.56~hr.

Even modest elongation matters at the higher density. For a prolate spheroid rotating about a short axis, the approximate critical period is $(a/b)P_{\rm c}$ \citep{jewitt15IV,purdum21Gault}. With $a/b=1.11$, this gives 3.66 and 2.59~hr for $\rho=1$ and $2~{\rm g\,cm^{-3}}$, respectively. Both trial B solutions have nearly this equatorial ratio, but both have $c<b$ (Appendix~\ref{sec:shape}). Their inertia-equivalent semiaxes alone cannot determine local gravity or surface slopes.

Restoring the density and spin dependence in Equation~(3) of \citet{jewitt15IV}, we estimate the timescale for the Yarkovsky--O'Keefe--Radzievskii--Paddack (\mbox{YORP}) torque to change the spin of 311P,
\begin{equation}
\tau_{\rm Y}\equiv\frac{L}{|T_{\rm Y}|}\sim 4~{\rm Myr}
\left(\frac{R}{1~{\rm km}}\right)^2
\left(\frac{a}{3~{\rm au}}\right)^2
\left(\frac{\rho}{2~{\rm g\,cm^{-3}}}\right)
\left(\frac{5~{\rm hr}}{P_{\rm spin}}\right),
\label{eq:yorp}
\end{equation}
where $L$ is the spin angular momentum, $T_{\rm Y}$ is the component of the torque along the spin axis and we approximate the heliocentric distance by the semimajor axis $a=2.189$~au. For $R=0.442$~km, we obtain 0.42~Myr at the reference period of 5~hr and density of $2~{\rm g\,cm^{-3}}$. At 2.56~hr, $\tau_{\rm Y}\sim0.41$ and 0.81~Myr for $\rho=1$ and $2~{\rm g\,cm^{-3}}$. For a constant positive torque and fixed moment of inertia, spin-up from an assumed 5~hr period to 2.56~hr would take $(1-P_{\rm spin}/(5~{\rm hr}))\tau_{\rm Y}$, or about 0.2 and 0.4~Myr, respectively. Neither retrograde pole at 2.56~hr fixes the sign of the \mbox{YORP} torque. Shape, surface texture, thermal properties and obliquity can change these times by an order of magnitude \citep{jewitt15IV,vok15}.

At $\rho=1~{\rm g\,cm^{-3}}$, 311P would reach the spherical centrifugal limit before spinning up to 2.56~hr. To estimate the cohesion required to retain a block at the equator, we follow \citet[Equation~(4)]{jewitt15IV} and take a block of size $r_s\ll R$, mass $m_s\sim\rho r_s^3$ and contact area $\sim r_s^2$. The minimum cohesion required to prevent radial separation is then
\begin{equation}
S_{\min}\sim\frac{m_s R}{r_s^2}\left[\omega^2-\omega_{\rm c}^2\right]_+
\sim\frac{4r_s}{R}\left[\overline{\sigma}\right]_+,
\label{eq:contact}
\end{equation}
where $\omega=2\pi/P_{\rm spin}$, $\omega_{\rm c}=2\pi/P_{\rm c}$ and $[x]_+=\max(x,0)$. At 2.56~hr and $1~{\rm g\,cm^{-3}}$, $\omega^2/\omega_{\rm c}^2=1.66$, so we retain self-gravity. Equation~\ref{eq:contact} gives $S_{\min}\sim0.08$~Pa for a 1~m block and $\sim0.8$~Pa for a 10~m block, compared with 9.0~Pa across the nucleus (Equation~\ref{eq:stress}). A smaller contact area would require a larger stress. At $2~{\rm g\,cm^{-3}}$, gravity alone retains either block on the sphere. We chose these sizes for illustration, since our images do not resolve individual blocks.

A grain moving at $2~{\rm m~s^{-1}}$ in the sky plane would travel 160~km between our PS1 and UH88 observations, well within the $\sim2600$~km aperture radius if released at discovery. For a $100~\mu$m grain starting from rest under radiation pressure alone, the aperture crossing time is $\sim22$~days. The similar cross sections on August 15 and 16 are therefore compatible with an ejection that had already ceased when we discovered 311P.

If 311P rotated in $\sim2.56$~hr in 2013, centrifugal acceleration could have aided the loss of material near the equator at either density. The irregular spacing of the nine ejections \citep{jewitt15} could reflect the supply of regolith to the equator, as proposed for Gault \citep{scheeres15Slides,jewitt15IV,purdum21Gault}. The upper limit of 2~days on the duration of the ejection that produced tail F \citep{liu23} allows at most $\sim19$ rotations at this period. The tail widths cannot distinguish a single landslide from repeated shedding over several turns. For $\rho=1$ and $2~{\rm g\,cm^{-3}}$, our adopted radius gives nucleus masses of $3.62\times10^{11}$ and $7.23\times10^{11}$~kg. The lower limit of $3\times10^7$~kg of dust inferred by \citet{liu23} corresponds to at least $8.3\times10^{-5}$ and $4.1\times10^{-5}$ of these masses, respectively. A weak surface layer could supply the dust while a stronger interior remained intact \citep{hirabayashi15P5}.

For comparison, \citet{jewitt15IV} estimated a cohesive strength of 16--140~Pa for the precursor of P/2013~R3 from the sizes and relative speeds of its fragments \citep{jewitt14R3,jewitt17R3}. For an ellipsoid with a density of 1--1.5~g~cm$^{-3}$, \citet{hirabayashi14R3} obtained 40--210~Pa. The dust tails of 311P give no comparable constraint on its internal strength. Radar sounding could reveal layering beneath the surface \citep{guanRadar24,du25,liRadar25}, provided that the subsurface echoes can be distinguished from reflections off the irregular surface \citep{guanRadar26}.

\subsection{Observing 311P with \textit{Tianwen-2}}\label{sec:tianwen}

The diameter remains uncertain even with the W3 constraint (Appendix~\ref{app:thermal_w3}). It determines whether the narrow-angle camera can image the entire nucleus. At the planned observing distance of $\sim20$~km \citep[Section~2.4.4]{zhang26}, a spherical nucleus with our adopted diameter of 883~m would subtend $2.5^\circ$, compared with $1.1^\circ$ for the 0.38~km diameter inferred by \citet{jewitt18}. The diagonal field is $2.9^\circ$ \citep{wuAngle25,zhang26}. At the larger diameter the limb could extend outside the frame, while the medium-angle camera could image the entire disk throughout a rotation \citep{liuCamera25,liuFlight25}.

The combined photometry favors a 2.56~hr sidereal period at each angular limit in Table~\ref{tab:anglelimits}. At the nominal $5^\circ$ limit, the next distinct minimum is at 2.706~hr. The small difference in RMS and the preference for 2.66~hr without HST leave the period uncertain. Comparing only 2.55--2.58 and 2.65--2.67~hr, we found a lower RMS in the shorter interval for all 14 single-visit omissions at $5^\circ$ and for eight at both $7.5^\circ$ and $10^\circ$.
We cannot predict the encounter phase. Starting at the same phase, the 2.56 and 2.706~hr solutions differ in sidereal rotation angle by $41^\circ$ over the 5.45~hr spanned by our APO observations. Over the same interval the 2.51~hr model advances $16^\circ$ farther than the 2.56~hr model (Section~\ref{sec:spin311}). Tracking a surface feature would distinguish a full turn from successive brightness maxima, particularly at 2.51 and 3.76~hr. Images at different aspects could also test the two retrograde poles at 2.56~hr and constrain the poorly determined polar thickness from the changing outline of the nucleus (Table~\ref{tab:families256}).

Our estimates of the dust mass in the discovery images scale linearly with the adopted grain radius (Section~\ref{sec:obs_imaging}). If 311P is active at the rendezvous, the dust analyzer could measure the sizes and speeds of individual grains \citep{liDust24,liDust25,tan26}. Laboratory measurements show how the grain shape and orientation affect the size inferred from the scattered light \citep{cuiDust25,liScatter26}. Simultaneous ground-based profiles of the tail (Figure~\ref{fig:tail_profiles}) could test whether these grains account for the light scattered thousands of kilometers from the nucleus.

At 20~km the spacecraft would sample dust well inside the inner radius of our GMOS-S annulus (2866~km). The instruments on \textit{Tianwen-2} \citep{xuPayload25,renPayload25} could record spectra of fresh ejecta \citep{zhugeDust25} and search for gas released with the dust \citep{liuVol25,suParticle25}. The sensitivity to a tenuous gas at 311P depends in part on the efficiency of ion collection \citep{wangGas25}. Given the short durations inferred for the 2013 ejections, a gas nondetection between episodes would place little constraint on the contribution of sublimation during an outburst.

Even if 311P is inactive, we can test how close its surface is to centrifugal balance. In simulations of the rendezvous, \citet{yang24} found that combining landmark positions with radio tracking improved the determination of both the spin and the gravitational parameter $G_{\rm N}M$. Dust emission, if present, could perturb the spacecraft trajectory \citep{yang26}. A mass from tracking and a volume from resolved images would give the bulk density. Together with the measured shape and spin, these would allow us to locate regions of low effective gravity on 311P and compare them with the sites of any mass loss.

\begin{acknowledgments}
D.~J.~Tholen provided the UH88 images obtained by M.~Micheli. J.~T.~Rayner advised us on the MORIS calibration. We thank Adwin Boogert for his help with the MORIS observations as support astronomer for IRTF program 2023B021. C.~Matulonis operated the telescope, and S.~J.~Bus helped plan the observations. B.~T.~Bolin and L.-M.~Abron obtained the Keck~I/MOSFIRE images under program 2024A\_R496 (PI B.~T.~Bolin). We thank Ian Wong, Matthew Belyakov, J.~Walawender and T.~Ridenour for their help with the Keck observations.

S.~Stewart observed 311P at Gemini North (GN-2023B-FT-109) with assistance from M.~Rodr\'iguez-Henr\'iquez. T.~Mo\v{c}nik and A.~Cikota coordinated the follow-up calibrations, and C.~Fremling performed the initial spectral reduction. E.~R.~Carrasco obtained the Gemini South images (GS-2025B-FT-203). We used Pan-STARRS1 photometry, the JPL Horizons ephemeris service, and asteroid taxonomy data archived by the NASA Planetary Data System. We thank Gordan Jane\v{s} and the University of Rijeka's Center for Advanced Computing and Modelling for access to the Bura supercomputer.

We used observations obtained with ESO telescopes at the La Silla Paranal Observatory under programs 184.C-1143(H) and 097.C-0912(A), and archival NASA/ESA \textit{Hubble Space Telescope} observations from programs 13475, 13609, and 13866. The Space Telescope Science Institute is operated by the Association of Universities for Research in Astronomy, Inc., under NASA contract NAS5-26555.

Based on observations obtained at the international Gemini Observatory, a program of NSF NOIRLab, which is managed by the Association of Universities for Research in Astronomy (AURA) under a cooperative agreement with the U.S. National Science Foundation on behalf of the Gemini Observatory partnership: the U.S. National Science Foundation (United States), National Research Council (Canada), Agencia Nacional de Investigaci\'{o}n y Desarrollo (Chile), Ministerio de Ciencia, Tecnolog\'{i}a e Innovaci\'{o}n (Argentina), Minist\'{e}rio da Ci\^{e}ncia, Tecnologia, Inova\c{c}\~{o}es e Comunica\c{c}\~{o}es (Brazil), and Korea Astronomy and Space Science Institute (Republic of Korea).

This work was supported by a NASA-Keck PI Data Award, administered by
the NASA Exoplanet Science Institute. Data presented herein were obtained
at the W.~M.~Keck Observatory from telescope time allocated to the
National Aeronautics and Space Administration through the agency's
scientific partnership with the California Institute of Technology and the
University of California. The Observatory was made possible by the
generous financial support of the W.~M.~Keck Foundation.
Keck Observatory is a private 501(c)(3) nonprofit organization. The raw Keck Observatory data presented herein, once public, can be accessed from the Keck Observatory Archive (KOA), which is operated by the W. M. Keck Observatory and the NASA Exoplanet Science Institute (NExScI), under contract with the National Aeronautics and Space Administration.

We retrieved the W3 frames from the WISE All-Sky 4-band Single-Exposure Images (\href{https://doi.org/10.26131/IRSA152}{doi:10.26131/IRSA152}). This research has made use of the NASA/IPAC Infrared Science Archive (IRSA), which is funded by NASA and operated by the California Institute of Technology. NASA funded WISE, a joint project of the University of California, Los Angeles, and the Jet Propulsion Laboratory/California Institute of Technology.

We used the Minor Planet Physical Properties Catalogue (MP3C) maintained by the Observatoire de la C\^ote d'Azur and the School of Physics and Astronomy at the University of Leicester.

The authors wish to recognize and acknowledge the very significant cultural role and reverence that the summit of Maunakea has always had within the Native Hawaiian community. We are most fortunate to have the opportunity to conduct observations from this mountain.
\end{acknowledgments}
\facilities{WISE, IRSA, PS1, UH:2.2m, NTT (EFOSC2), HST (WFC3), VLT (FORS2), IRTF (MORIS), ARC (ARCTIC), Gemini:North (GMOS), \mbox{Gemini:South} (GMOS), Keck:I (MOSFIRE)}
\FloatBarrier
\appendix
\section{Imaging and light curves}\label{sec:obs_methods}

We registered the PS1 images on 311P \citep{bolin25twilight} and subtracted the sky at $7''$--$10''$. Four stars transformed from $g,r$ to $w$ \citep{obsTonry2012} gave a zero-point uncertainty of 0.04~mag. We trailed their profiles by $0.37''$. Varying the PSF normalization radius from $0.75''$ to $1.5''$ reduced the resolved fraction from 20.9\% to 9.9\%. The UH88 astrometry from 24--25 SDSS stars \citep{ahumada20} agreed with Horizons to $0.18''$ \citep{jpl311P}. A separate PS1 calibration transformed to SDSS gave $r=20.73\pm0.05$~mag \citep{obsTonry2012,bolin23NT}. Stellar trails ($1.80''$--$2.50''$) exceeded the $1.01''$ relative motion. We convolved 311P and the stars with each other's inferred trails. Using only the predicted motion or directly subtracting a moving PSF gave excesses of 10.6\% and 21.3\%, respectively.

For display we subtracted 237 field sources per UH88 image, excluding centers within $10''$ of 311P or $3.2''$ of the tail axis out to $145''$. No artificial source on 40 PS1 or 160 UH88 control tracks matched the brightest $20^\circ$ sector at $3''$--$6''$ \citep{sonnett11,ferellec23}. We rotated a $1.6''$ strip with flanking strips offset by $\pm2.4''$ (Figure~\ref{fig:tail_profiles}). Along the outer tail we used $3''$ strips at offsets of $0,\pm4.5''$, requiring 65\% coverage in each strip and at least three exposures. Shifting the UH88 bins by $10''$ moved the last detection to $50''$--$70''$. At $80''$--$160''$ one of 99 controls matched the peak over 21 directions, but we chose the radial range and Gaussian width after inspecting the images.

For dust magnitude $m_d$, solar magnitude $m_\odot$ and distances in au, the cross section and mass of spherical grains are \citep{bowell89,bolin21LD2}
\[
 C_d=\frac{\pi (1~{\rm au})^2r_h^2\Delta^2}{p_d\Phi(\alpha)}10^{0.4(m_\odot-m_d)},\qquad
 M_d=\tfrac43\rho_d a_d C_d .
\]
We adopted $p_d=0.05$, $\rho_d=1000$~kg~m$^{-3}$, the $H,G$ phase function $\Phi(\alpha)$ with $G=0.15$ for dust and 0.25 for the nucleus \citep{jewitt18}, and solar $w,r,i=-26.87,-26.93,-27.05$~mag AB and $V=-26.75$~mag Vega \citep{willmer18}. For turnaround distance $\ell$, $v=(2\beta g_\odot\ell/r_h^2)^{1/2}$, where $\beta=0.574(1~\mu{\rm m}/a_d)$ and $g_\odot=0.00593$~m~s$^{-2}$ at 1~au \citep{burns79,jewittMeech87,bolin3ispec}. Steady isotropic flow gives $\dot M_d=2vM_d/(\pi R_{\rm ap})$ within projected radius $R_{\rm ap}$ \citep{bolin26N2}.

For GMOS-S we transformed PS1 to SDSS $i$ with 29 stars \citep{obsTonry2012}, assuming the dust shares the color of 311P. We used Moffat profiles ($0.65''$ FWHM) for the controls because stars trailed by $1.9''$. For travel time $t(x)\propto x^q$, subtracting the mean sky at radii $(x_3,x_4)=(3.20'',4.32'')$ from $(x_1,x_2)=(1.62'',2.16'')$ retains a fraction
\[
 \eta=1-\frac{x_2^2-x_1^2}{x_4^2-x_3^2}
             \frac{x_4^q-x_3^q}{x_2^q-x_1^q}.
\]
For radiation pressure alone, $t(x)=[2xr_h^2/(\beta g_\odot\sin\alpha)]^{1/2}$ with $x$ in meters, so $q=1/2$ and $\eta=0.644$. We corrected three times the scatter in 44 offset annuli for this loss and divided the corresponding mass by the crossing time. In the antisolar sector we used $\max(0,F)+3\sigma$ for net flux $F$ and scatter $\sigma$ among 461 controls. We recovered 73\% of an injected tail with cumulative flux proportional to $x^{1/2}$, falling to 43--44\% at offsets of $10^\circ$.

We subtracted the stationary field using adjacent GMOS-S frames. For the last five MORIS integrations the comparison stars gave a common fractional calibration uncertainty of 0.0198. In Figure~\ref{fig:orbit} we matched AstDyS and NEOWISE by number, taking median positive albedos from unflagged fits with free diameter and albedo \citep{mainzer19}. We used osculating elements for 12 active objects lacking proper elements \citep{xin24,hsieh18}.

\section{Reflectance and colors}\label{app:reflect}

We calibrated the GMOS-N R150 spectra with 30 CuAr lines (rms 0.74~\AA). Above 5200~\AA\ we divided by HD~13545 \citep{bolin23Dink,bolin24E3}, normalized to eight bins centered at 5650--6450~\AA\ excluding 6350~\AA, and masked seven sky and telluric features. At 4600--5200~\AA\ we subtracted the mean of the other two slit positions, fitted Moffat profiles with width $\propto\lambda^{-0.2}$ and estimated covariance from artificial sources at 54 positions per exposure. We excluded the overlapping 4900--5200~\AA\ measurement and rejected the 4750~\AA\ bin by inspection. Restoring that bin gives a slope of $+0.90\pm0.50\%$ per $0.1\,\mu$m. A second aperture extraction with the five blue bins gives $+2.16\pm0.56\%$ per $0.1\,\mu$m. Fitting all 47 plotted bins and $Y-J$ gives $\chi_\nu^2=0.723,0.787,5.802$ for Cg, C and S ($\nu=47$).

We integrated the solar spectrum (ASTM G173) times the reflectance through the Sloan responses \citep{doi2010sdss}, interpolating across the detector gap. We held reflectance constant over 2.7\% of $z$ and used $0.912\pm0.026$ below 4650~\AA, including its covariance with the blue bins. Linear extrapolation gives $g-r=0.475\pm0.101$~mag.

We fitted MOSFIRE profiles at predicted positions, measuring noise on offset tracks and throughput with artificial sources. We transformed PS1 $y$ and 2MASS photometry to MOSFIRE to account for passband differences \citep{beniyama25pt5}. All standards were redder than the Sun in $z-y$ (jackknife error in $Y$, 0.031~mag). Rotation during the 18.6~min between bands could affect $Y-J$. Integrating solar-weighted templates through MOSFIRE filters \citep{bolin26qq8} gives $Y-J=-0.019,-0.006,+0.097$~mag AB for C, Cg and S, respectively \citep[cf.\ Table~A.1]{popescu2018movis}.

To normalize the infrared reflectances we remeasured the 72 APO exposures with aperture radius 11 pixels, sky radii of 16--24 pixels, 180 offset tracks and 15--23 PS1 stars per frame. The median calibrated-to-differential flux ratio gave $r=21.849\pm0.030$~mag AB. At constant cross section, distance and phase corrections of $+0.757$ and $+0.089$~mag ($G=0.15$) give $r=22.695$ at Keck. For $b=Y,J$,
\renewcommand*{\theHequation}{B.\arabic{equation}}
\begin{equation}
R_b/R_r=10^{0.4[(r-b)_{311{\rm P}}-(r-b)_\odot]}.\label{eq:irscale72}
\end{equation}
We found $R_Y/R_r=1.041$ and $R_J/R_r=1.138$ (central 68\% intervals 0.962--1.126 and 0.994--1.304). Each of 300,000 Gaussian draws shared one $r$ across both bands. We interpolated from $R_{\rm sh}/R_r=1.004\pm0.029$ at $0.731\,\mu$m to $J$ at $1.252\,\mu$m for the continuum at $1.047\,\mu$m. Errors exclude changes in aspect, rotational phase and activity between epochs.

\section{Light-curve inversion and sensitivity to sampling}\label{app:spin}

For the rotation analysis we rejected nine APO exposures near field sources, two with defective pixels and 12 by inspection. This last step could bias the sample. For the remaining 72 exposures we iterated the centroids five times, allowing shifts of up to 2.5 binned pixels. We used a 5.5~pixel aperture radius, subdividing boundary pixels into $24\times24$ cells, and a 7.5--18.5~pixel sky annulus with three passes of $3\sigma$ pixel rejection. We subtracted the mean instrumental magnitude of three stars to obtain $\Delta m$ and normalized $10^{-0.4\Delta m}(r_h\Delta)^2$ to unit mean.

We corrected the times for light travel and fitted a convex shape with spherical harmonics through degree and order three, a convexity regularization coefficient of 0.1 and Lommel--Seeliger scattering with a Lambert coefficient of 0.1. We sampled $f_k=(0.5-0.375k/3{,}136{,}000)~{\rm hr}^{-1}$ for integer $0\leq k\leq3{,}136{,}000$, a step of 0.01253 cycle over 4364.94 days. At each frequency we ran 200 iterations from each of six ecliptic poles $(\lambda,\beta)=(0,0)$, $(180,0)$, $(90,\pm60)$ and $(240,\pm60)$ in degrees. We ranked the 18,816,006 fits by their RMS in percent, $100\sqrt{\langle[(F_i-M_i)/\bar F_{j(i)}]^2\rangle}$, where $F_i$ and $M_i$ are measured and modeled fluxes and $\bar F_{j(i)}$ is the observed mean of the corresponding light curve. Each point had unit weight. We selected the lowest RMS for which the spin axis lay within the specified angle of the maximum-inertia axis of a homogeneous model (Table~\ref{tab:anglelimits}). The nominal $5^\circ$ limit has no assigned confidence level.

\begin{table*}[!htbp]
\centering\small
\caption{Full-sample minima and sensitivity of the uniform 2--8~hr search to data selection\label{tab:anglelimits}}
\begin{tabular*}{.98\textwidth}{@{\extracolsep{\fill}}rcrrrrrrr@{}}
\hline
Limit & Pole at B & RMS$_{\rm B}$ & $P_2$ & RMS$_2$ & $\Delta$RMS & APO cuts & Telescope & HST visit\\
(deg) & & (\%) & (hr) & (\%) & (pp) & & omitted & omitted\\
\hline
3   & II & 4.47487 & 2.601841056 & 4.50728 & 0.03241 & 10/15 & 2/6 & 13/14\\
5   & I  & 4.46998 & 2.705995644 & 4.48963 & 0.01964 & 10/15 & 1/6 & 12/14\\
7.5 & I  & 4.46998 & 2.668317915 & 4.47536 & 0.00537 & 4/15 & 0/6 & 7/14\\
10  & I  & 4.46998 & 2.508505752 & 4.47496 & 0.00497 & 2/15 & 0/6 & 7/14\\
\hline
\end{tabular*}
\par\smallskip
\begin{minipage}{.98\textwidth}\footnotesize
\textit{Note.} Trial B (2.561632910~hr) led at each limit on all 348 points. $P_2$ is the next minimum separated by at least one rotation over the observing span. We computed $\mathrm{RMS}_2-\mathrm{RMS}_{\rm B}$ in percentage points before rounding. The last three columns count subsets with a global minimum in 2.55--2.58~hr. We applied all four limits to the same fits for each subset.
\end{minipage}\par
\vspace{-4pt}
\end{table*}

\begin{figure*}[p]
\centering
\includegraphics[width=.998\textwidth]{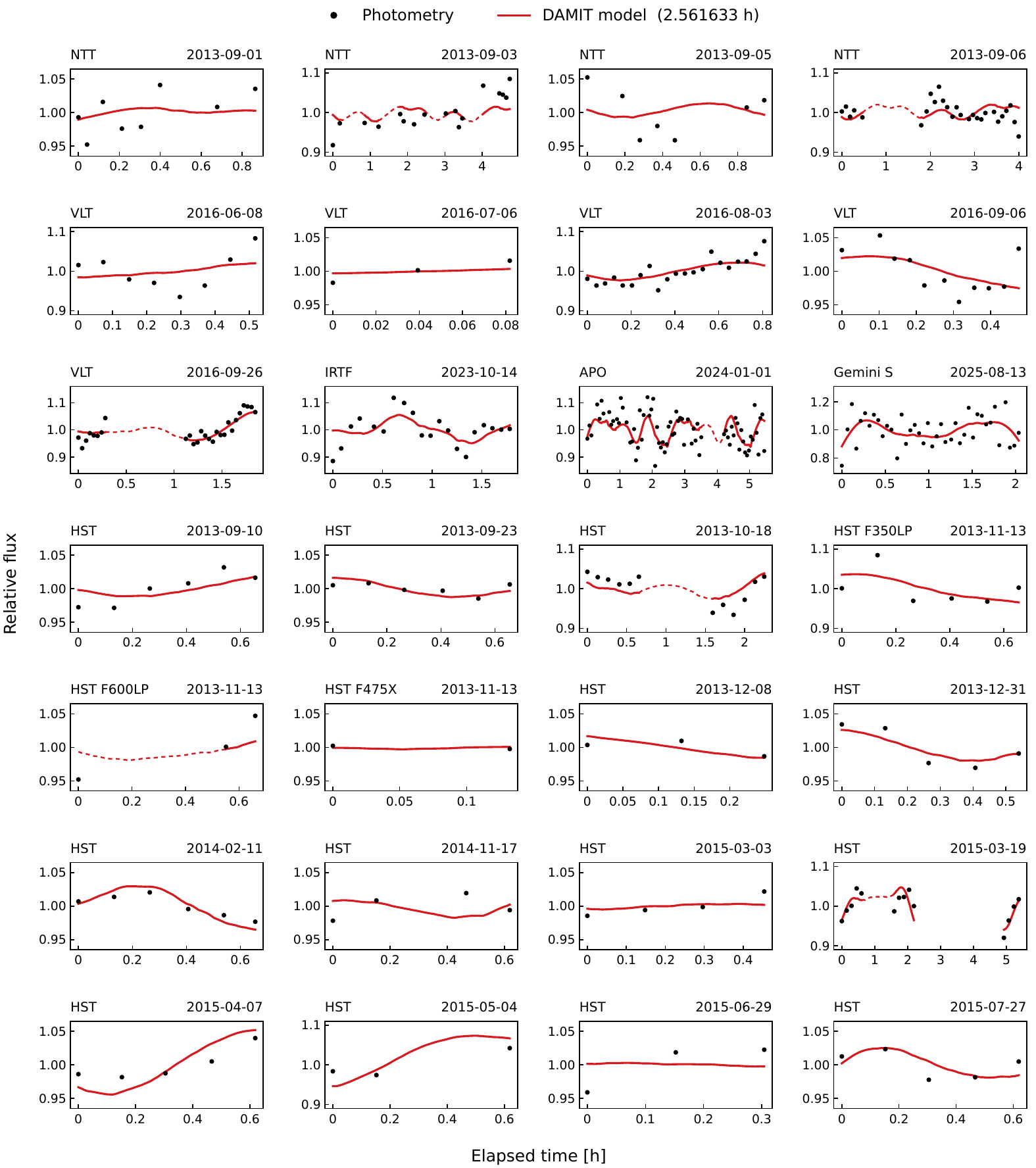}
\caption{The 28 light curves of 311P by observatory. Black points show all 348 measurements. The red line gives the joint 2.561632910~hr model at the nominal Family~I pole $(340.3^\circ,-36.0^\circ)$, accounting for the changing observing geometry. Time runs from the first light-time-corrected epoch in each series. The headers give the UT start dates. Fluxes are relative to the mean of each series. The scales vary. Dashes span gaps longer than 0.5~hr. The gap across the six excluded HST exposures on 2015 March 19 is blank. The three HST filters on 2013 November 13 have separate normalizations.}\label{fig:observatorycurves}
\end{figure*}

\subsection{APO selection}\label{sec:clip348}
We fitted the 276 non-APO points at 2.561632126, 2.705995644, 2.508503495 and 3.763323437~hr. At the last period none of the six starts passed the $5^\circ$ check. We added 24 starts for this prediction alone and used the best two passing poles, $(16.89^\circ,-35.38^\circ)$ and $(310.27^\circ,-32.45^\circ)$. For each of the five predictions, we scaled $M_i$ at each APO epoch by the median $k_i$ of the other 71 ratios $F_j/M_j$. With $\sigma_i$ the flux error and MAD the median absolute deviation of those ratios, we used
\[
\sigma_{k_i}=\frac{1.25331}{\sqrt{71}}\max\!\left[1.4826\,{\rm MAD},\,{\rm median}_{j\ne i}(\sigma_j/M_j)\right],
\quad z_i=\frac{F_i-k_iM_i}{\sqrt{\sigma_i^2+M_i^2\sigma_{k_i}^2}} .
\]
We applied each cut once to the absolute standardized residual $|z_i|$, retaining the same exposures at every frequency and refitting shape and pole. All selections retained the 276 non-APO points. At $5^\circ$, retaining 61 APO points with the second 3.76~hr prediction gave a global minimum at 2.731284~hr, despite a better fit in 2.55--2.58 than in 2.69--2.72~hr. The shorter interval led in 14 of 15 such restricted comparisons. With the periods fixed, B gave a lower RMS than 2.705995644~hr in 13 of 14 pairs passing at both periods. Only B passed in the other selection.

\subsection{Telescope and visit omissions}\label{sec:omissions}
We repeated the full search for each of six telescope omissions and 14 single HST visit omissions. We used the same grid, weights, six initial poles and iteration limit for each subset and re-screened the stored fits at each angular limit. We restored all 348 measurements and repeated the inversion at each of the 14 periods selected by the telescope omissions and the 11 periods selected by the visit omissions. Trial B led at every limit in both comparisons.

For the fixed comparison of B with 2.660434384~hr, we summed squared residuals by visit after normalizing the three 2013 November 13 filters separately. We then omitted one visit at a time and refitted the shape and pole at both periods. Dropping the entire March 19 visit left 334 points and gave 4.5328\% at B and 4.7496\% at 2.660434384~hr.

\subsection{Resampling and pole recovery}\label{sec:bootstrap}
In 160 bootstrap draws we resampled the points within each of the 28 light curves with replacement, preserving the size of each curve. In another 160 draws we kept APO once and resampled the other 25 visits, keeping simultaneous filters together. Each fixed period used the same draws, six starts and 200 iterations, with shapes reconstructed from facet areas and normals. We compared RMS only where all periods under consideration passed. At $5^\circ$, B gave a lower RMS than 2.705995644, 2.508503495 and 3.763323437~hr in 74/97, 74/102 and 103/110 pairs within curves and 93/105, 78/111 and 113/120 by visit. At $7.5^\circ$, the central 68\% intervals for $\mathrm{RMS}_{2.668318}-\mathrm{RMS}_{\rm B}$ were $[-0.067,0.261]$ and $[-0.047,0.262]$ percentage points.

\begin{samepage}
We grouped retrograde poles within $20^\circ$ of $(339.1^\circ,-40.7^\circ)$ and $(156.3^\circ,-56.9^\circ)$, retaining the lowest RMS per family per draw across the off-grid trial A (2.561632000~hr, 4.4685\%), B and C (2.561631341~hr, the trial selected without NTT). The three periods sample one minimum (Table~\ref{tab:families256}). The matching radius applies to the pole direction on the sky. For the two-period comparison at $7.5^\circ$, we counted a match within $20^\circ$ of either full-sample pole at the period being tested.\par
\end{samepage}
\begin{table*}[!htbp]
\centering
\caption{Spin poles and inertia-equivalent axis ratios near 2.56 hr}\label{tab:families256}
\small
\renewcommand{\arraystretch}{1.12}
\begin{tabular}{@{}lcccc@{}}
\hline
 & \multicolumn{2}{c}{Within light curves} & \multicolumn{2}{c}{Whole visits}\\
\cline{2-3}\cline{4-5}
Quantity & Family I & Family II & Family I & Family II\\
\hline
Draws & 107 & 110 & 109 & 93\\
Longitude $\lambda$ (deg) & $341.1^{+6.6}_{-5.6}$ & $157.2^{+8.4}_{-6.3}$ & $340.3^{+3.2}_{-4.7}$ & $156.1^{+2.5}_{-5.2}$\\
Latitude $\beta$ (deg) & $-40.8^{+5.2}_{-8.0}$ & $-54.5^{+6.8}_{-7.2}$ & $-45.2^{+6.2}_{-6.3}$ & $-53.0^{+5.8}_{-7.0}$\\
$a/b$ & $1.117^{+0.032}_{-0.022}$ & $1.118^{+0.031}_{-0.040}$ & $1.107^{+0.025}_{-0.015}$ & $1.115^{+0.022}_{-0.022}$\\
$c/b$ & $0.588^{+0.116}_{-0.117}$ & $0.580^{+0.086}_{-0.107}$ & $0.509^{+0.121}_{-0.068}$ & $0.601^{+0.061}_{-0.094}$\\
\hline
\end{tabular}
\par\smallskip
\begin{minipage}{.97\textwidth}\footnotesize
\textit{Note.} Counts refer to 160 draws per scheme. We give marginal medians and distances to the 16th and 84th percentiles conditional on recovery. For the combined axial ratios we kept the lower-RMS fit when both families were recovered. This gives 128 distinct draws within curves and 119 by visit. The abstract uses the within-curve draws, which retain all visits and resample the APO data.
\end{minipage}\par
\vspace{-4pt}
\end{table*}

\FloatBarrier
\subsection{Local period uncertainty and shape}\label{sec:shape}
At B, the best fits in Families~I and II give $(a/b,c/b)=(1.126,0.676)$ and $(1.110,0.515)$, respectively. For the local period and harmonic tests alone we reconstructed times and fluxes from the archived folds, matching the geometry at 322 epochs and estimating it for four HST and 22 FORS2 exposures. Starting at B, we refitted period, pole and shape, requiring agreement within half a cycle over the observing span. The 16th--84th percentiles were 2.5616317--2.5616365~hr within curves (111 passing draws) and 2.5616300--2.5616361~hr by visit (123). Changing the estimated geometry shifted the fitted period by up to 0.010~s.

Refitting the four fixed periods from 30 poles at each harmonic degree and order from three to six favored B throughout. Its threefold radial semiamplitude $A_3=2|\langle r(\phi)e^{-3{\rm i}\phi}\rangle|/\langle r(\phi)\rangle$ ranged from 5.9\% to 11.0\%, averaging the polar limb radius $r$ over azimuth $\phi$. In 4 of 48 noisy simulations of a smooth $1.11:1:0.68$ ellipsoid at the Family~I pole, the fitted $A_3$ equaled or exceeded the 11\% measured for 311P at degree three.

\subsection{Matched bootstrap comparisons at four inertia-axis limits}\label{sec:matched}

We compared trial~B (2.561632910~hr) with 2.508505752 and 2.668317915~hr on the same draws (Appendix~\ref{sec:bootstrap}). The 2.508505752~hr trial differs from 2.508503495~hr in the four-period test. For each draw and period we applied all four limits to the same six fits and kept the lowest passing RMS regardless of spin sense. We used standard meshes for the original sample and support-plane meshes for the draws. Both admitted the same starts on the original sample.

\begin{table*}[!htbp]
\centering\small
\caption{Fits to all 348 measurements at the three fixed periods\label{tab:matchedfull}}
\begin{tabular*}{.91\textwidth}{@{\extracolsep{\fill}}rccccc@{}}
\hline
Limit & \multicolumn{3}{c}{RMS (\%)} & \multicolumn{2}{c}{Pole at trial B}\\
\cline{2-4}\cline{5-6}
(deg) & 2.508506~hr & 2.561633~hr & 2.668318~hr & Family & Offset (deg)\\
\hline
3 & 5.02545 & 4.47487 & --- & II & 2.63\\
5 & 5.02545 & 4.46998 & --- & I & 4.86\\
7.5 & 5.02545 & 4.46998 & 4.47536 & I & 4.86\\
10 & 4.47496 & 4.46998 & 4.47536 & I & 4.86\\
\hline
\end{tabular*}
\par\smallskip
\begin{minipage}{.91\textwidth}\footnotesize
\textit{Note.} A dash indicates that none of the six fits passed the inertia-axis check. The best fit at 2.508506~hr has a $9.05^\circ$ offset. Only a poorer prograde fit passes at the three tighter limits.
\end{minipage}\par\vspace{-3pt}
\end{table*}

Trial~B gave the lowest RMS at all four limits on the full sample (Table~\ref{tab:matchedfull}). The draws that passed at $3^\circ$ qualified at every limit, allowing us to compare the three periods on a common set of draws (Table~\ref{tab:matchedcuts}). At B, 89.6--98.1\% of passing draws were retrograde, while the median $c/b$ ranged from 0.50 to 0.67 with overlapping intervals (Table~\ref{tab:matchedspin}).

\begin{table*}[!htbp]
\centering\small\setlength{\tabcolsep}{3pt}\renewcommand{\arraystretch}{1.08}
\caption{Bootstrap draws in which each fixed period gave the lowest RMS\label{tab:matchedcuts}}
\begin{tabular*}{.98\textwidth}{@{\extracolsep{\fill}}lr rccc rccc@{}}
\hline
Resampling & Limit & \multicolumn{4}{c}{Eligible at the stated limit} & \multicolumn{4}{c}{Eligible at all four limits}\\
\cline{3-6}\cline{7-10}
 & (deg) & $N$ & 2.508506 & 2.561633 & 2.668318 & $N$ & 2.508506 & 2.561633 & 2.668318\\
\hline
Within curves & 3 & 24 & 3~(12.5) & 15~(62.5) & 6~(25.0) & 24 & 3~(12.5) & 15~(62.5) & 6~(25.0)\\
 & 5 & 58 & 8~(13.8) & 33~(56.9) & 17~(29.3) & 24 & 5~(20.8) & 15~(62.5) & 4~(16.7)\\
 & 7.5 & 96 & 18~(18.8) & 53~(55.2) & 25~(26.0) & 24 & 6~(25.0) & 13~(54.2) & 5~(20.8)\\
 & 10 & 120 & 29~(24.2) & 52~(43.3) & 39~(32.5) & 24 & 8~(33.3) & 11~(45.8) & 5~(20.8)\\
\hline
Whole visits & 3 & 46 & 8~(17.4) & 30~(65.2) & 8~(17.4) & 46 & 8~(17.4) & 30~(65.2) & 8~(17.4)\\
 & 5 & 87 & 15~(17.2) & 62~(71.3) & 10~(11.5) & 46 & 7~(15.2) & 33~(71.7) & 6~(13.0)\\
 & 7.5 & 126 & 19~(15.1) & 76~(60.3) & 31~(24.6) & 46 & 5~(10.9) & 33~(71.7) & 8~(17.4)\\
 & 10 & 140 & 23~(16.4) & 79~(56.4) & 38~(27.1) & 46 & 7~(15.2) & 32~(69.6) & 7~(15.2)\\
\hline
\end{tabular*}
\par\smallskip
\begin{minipage}{.98\textwidth}\footnotesize
\textit{Note.} Periods are in hours. Trial~B is shown as 2.561633~hr. Of 160 draws per scheme, $N$ admitted fits at all three periods. Entries give counts (percent of $N$). The right-hand columns track the same 24 within-curve or 46 whole-visit draws, also included on the left. Table~\ref{tab:matchedpairs} requires only the corresponding pair to pass.
\end{minipage}\par\vspace{-3pt}
\end{table*}

\begin{table*}[!htbp]
\centering\small\renewcommand{\arraystretch}{.95}
\caption{Paired RMS differences between each alternative and trial B\label{tab:matchedpairs}}
\begin{tabular*}{.98\textwidth}{@{\extracolsep{\fill}}lrcccc@{}}
\hline
Resampling & Limit & \multicolumn{2}{c}{2.508506~hr} & \multicolumn{2}{c}{2.668318~hr}\\
\cline{3-4}\cline{5-6}
 & (deg) & B lower & $\Delta$RMS (pp) & B lower & $\Delta$RMS (pp)\\
\hline
Within curves & 3 & 46/60 & $0.194~[-0.083,0.392]$ & 24/38 & $0.084~[-0.137,0.258]$\\
 & 5 & 78/94 & $0.239~[-0.005,0.520]$ & 52/80 & $0.093~[-0.124,0.391]$\\
 & 7.5 & 97/127 & $0.199~[-0.041,0.509]$ & 82/118 & $0.092~[-0.067,0.261]$\\
 & 10 & 96/138 & $0.092~[-0.059,0.445]$ & 88/139 & $0.061~[-0.097,0.254]$\\
\hline
Whole visits & 3 & 57/75 & $0.163~[-0.040,0.412]$ & 42/56 & $0.192~[-0.049,0.311]$\\
 & 5 & 86/115 & $0.223~[-0.073,0.440]$ & 81/98 & $0.191~[-0.020,0.332]$\\
 & 7.5 & 111/140 & $0.147~[-0.046,0.426]$ & 89/133 & $0.098~[-0.047,0.262]$\\
 & 10 & 113/146 & $0.078~[-0.043,0.335]$ & 97/145 & $0.075~[-0.043,0.257]$\\
\hline
\end{tabular*}
\par\smallskip
\begin{minipage}{.98\textwidth}\footnotesize
\textit{Note.} Each fraction gives the share of draws favoring B among those admitting both periods in that pair. We report the median [16th, 84th percentiles] of $\Delta{\rm RMS}={\rm RMS}_{\rm alternative}-{\rm RMS}_{\rm B}$ in percentage points. Resampling can change the pole and shape enough for a fit to pass.
\end{minipage}\par\vspace{-3pt}
\end{table*}

\begin{table*}[!htbp]
\centering\small\renewcommand{\arraystretch}{.95}
\caption{Passing fits, rotation sense and axis ratios at trial B\label{tab:matchedspin}}
\begin{tabular*}{.98\textwidth}{@{\extracolsep{\fill}}lrcccccc@{}}
\hline
Resampling & Limit & \multicolumn{3}{c}{Passing draws} & \multicolumn{3}{c}{Trial B}\\
\cline{3-5}\cline{6-8}
 & (deg) & 2.508506 & B & 2.668318 & Retrograde & $a/b$ & $c/b$\\
\hline
Within curves & 3 & 96 & 96 & 65 & 86/96 & $1.064~[1.047,1.103]$ & $0.551~[0.373,0.763]$\\
 & 5 & 119 & 129 & 96 & 125/129 & $1.099~[1.060,1.137]$ & $0.608~[0.458,0.720]$\\
 & 7.5 & 133 & 151 & 124 & 148/151 & $1.124~[1.082,1.160]$ & $0.646~[0.544,0.754]$\\
 & 10 & 140 & 157 & 141 & 154/157 & $1.125~[1.087,1.162]$ & $0.670~[0.551,0.791]$\\
\hline
Whole visits & 3 & 127 & 90 & 95 & 81/90 & $1.067~[1.040,1.107]$ & $0.501~[0.424,0.681]$\\
 & 5 & 142 & 129 & 116 & 122/129 & $1.097~[1.044,1.127]$ & $0.561~[0.459,0.709]$\\
 & 7.5 & 151 & 148 & 144 & 143/148 & $1.112~[1.059,1.138]$ & $0.617~[0.483,0.771]$\\
 & 10 & 155 & 151 & 153 & 145/151 & $1.118~[1.071,1.139]$ & $0.638~[0.493,0.818]$\\
\hline
\end{tabular*}
\par\smallskip
\begin{minipage}{.98\textwidth}\footnotesize
\textit{Note.} Passing counts are out of 160 draws per period (hr). All passing draws at B contribute to the retrograde fraction (obliquity $>90^\circ$) and the median [16th, 84th percentiles] of the inertia-equivalent axis ratios, regardless of the other periods.
\end{minipage}\par\vspace{-3pt}
\end{table*}

\FloatBarrier

\section{Observing programs and asteroid samples}
\subsection{Observations of 311P}\label{app:programs311}

The PS1 discovery stack (survey PI K.~C.~Chambers) appears in \citet[Figure~7(c)]{hsieh15}. Our NTT photometry from 184.C-1143(H) (PI O.~R.~Hainaut) covers 2013 September 1, 3 and 6 \citep[Table~1]{obsHainaut2014} and includes seven NTT exposures on September 5, when their log lists CFHT. HST programs 13475, 13609 and 13866 (PI D.~Jewitt) contributed 12, 37 and 38 measurements, respectively. The dates of all 14 visits appear in the published logs \citep{jewitt13,moreno14,jewitt15,liu23,jewitt18}. The APO observations were obtained under 2023 Q4 JH07 (PI C.~M.~Lisse). B.~T.~Bolin was PI of IRTF 2023B021, GN-2023B-FT-109, GS-2025B-FT-203 and Keck 2024A\_R496.

\subsection{Family comparison}\label{app:family311}
We matched AstDyS proper elements (2024 June) to diameters in the Minor Planet Physical Properties Catalogue \citep[MP3C]{mp3c}. Our samples include 3,442 Flora \citep{nes15hcm}, 2,037 New Polana, 1,624 Eulalia \citep{walsh13} and 46 primordial family candidates \citep{athana22}, with median $p_V$ of 0.244, 0.061, 0.056 and 0.054, respectively. We compared each proper element separately. Hierarchical clustering of 660,060 numbered asteroids at $49~{\rm m\,s^{-1}}$ \citep{zapp90} linked 30 objects including Behrens. Of these, 13 also belong to Flora. Adding 311P recovered the Behrens link at $46~{\rm m\,s^{-1}}$ \citep{hsieh18,xin24}.

We reflected Flora's outer V-shape border about 2.200~au \citep{bolin18size}. At the proper semimajor axis of 311P the inward borders of the primordial, New Polana and Eulalia families \citep{delbo17} lie at $1/D=0.104$, 0.254 and $0.512~{\rm km^{-1}}$, respectively. Although $1/D=1.13~{\rm km^{-1}}$ places 311P within all three, every sampled Eulalia member has $a_{\rm p}>2.243$~au and $\sin i_{\rm p}<0.071$. The diameter of 311P assumes a C-type albedo and gives no independent evidence for composition.

\section{The WISE constraint on nucleus size}\label{app:thermal_w3}

\begin{figure*}[!htbp]
\centering
\includegraphics[trim=223.15bp 1.7bp 1.8bp 23.2bp,clip,width=.345\linewidth]{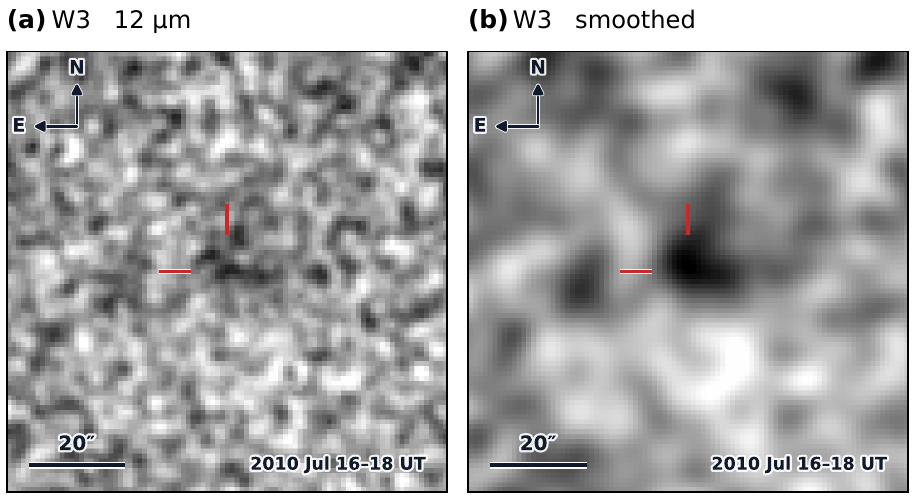}\hfill
\includegraphics[width=.635\linewidth]{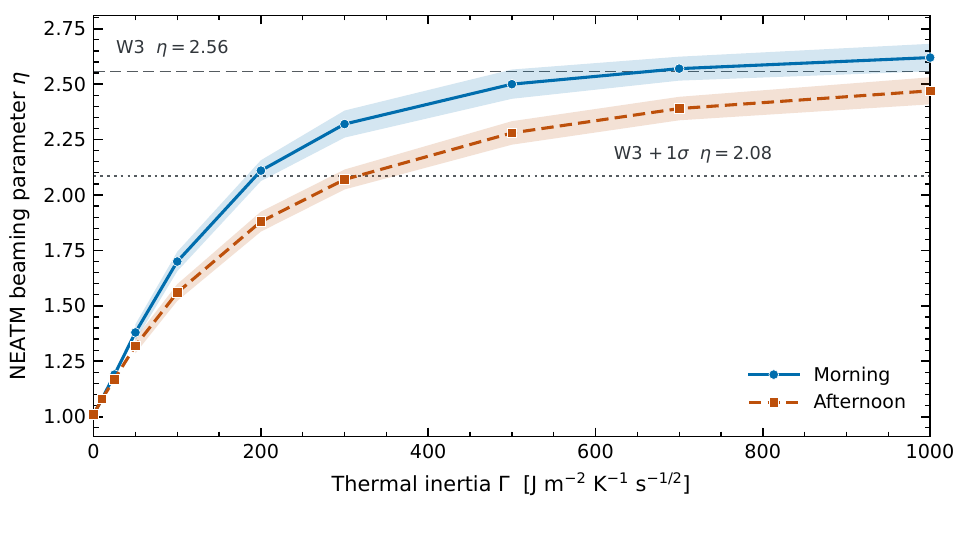}
\caption{\textit{Left.} WISE $12~\mu{\rm m}$ stack of twenty 8.8~s exposures weighted as for the photometry and smoothed with a $6.5''$ FWHM Gaussian. Red ticks mark 311P's predicted position. Darker pixels indicate higher flux. \textit{Right.} Effective NEATM beaming parameter versus thermal inertia for a 2.56~hr spin. We digitized the approximate morning (circles) and afternoon (squares) curves from Marco Delbo's smooth-sphere calculation. Shading illustrates 5\% flux errors. The measured uncertainty is 32\%. Horizontal lines give $\eta$ for $D=0.883$~km at the measured flux (dashed) and $1\sigma$ above it (dotted).\label{fig:w3stack}\label{fig:eta_gamma}}
\end{figure*}

We fitted the W3 point response at the predicted position of 311P in the WISE All-Sky Level~1b images from 2010 July 16--18 UT (PI E.~L.~Wright). One of 21 exposures lacked sufficient coverage. The inverse-variance mean of all 20 remaining fits, including negative fluxes, was $376\pm120~\mu{\rm Jy}$. The scatter increased the formal uncertainty by 2.2\%. Tests along 128 offset tracks supported the statistical errors, which exclude a 10\% calibration allowance and possible source confusion. For Figure~\ref{fig:w3stack} we masked flagged pixels, subtracted the median sky in a $25''$--$50''$ annulus and registered the images on a $1''$ grid using Horizons positions for WISE \citep{jpl311P}.

We integrated NEATM \citep{neatm98} over the W3 response \citep{wise10} at each epoch, assuming emissivity 0.90, $H_V=19.14$, $G=0.25$ and zero nightside emission. The weighted mean geometry was $r_h=2.070$~au, $\Delta=1.802$~au and $\alpha=29.4^\circ$. 

Attributing all the flux to the nucleus gives $D=0.50$~km for $\eta=1$. At $D=0.883$~km the required $\eta$ is 2.56, falling to 2.08 at $496~\mu{\rm Jy}$ and rising to 3.35 at $256~\mu{\rm Jy}$. Only the morning curve reaches 2.56. At a true flux $1\sigma$ above our measurement, both curves allow a lower thermal inertia. The direction of any flux error is unknown. The flux uncertainty, aspect, roughness and possible dust contribution leave the thermal inertia unconstrained.

\clearpage
\setlength{\columnsep}{18pt}
\bibliographystyle{aasjournalv7.1}
\bibliography{references,observing_refs}
\end{document}